\documentclass[11pt,letterpaper]{article}

\usepackage[margin=1in]{geometry}
\usepackage[T1]{fontenc}
\usepackage{lmodern}
\usepackage{amsmath,amssymb}
\usepackage{microtype}
\usepackage[numbers,sort&compress]{natbib}
\usepackage[hidelinks]{hyperref}

\providecommand{\settopmatter}[1]{}
\providecommand{\footnotetextcopyrightpermission}[1]{}

\usepackage{amsmath}
\usepackage{booktabs}
\usepackage{tabularx}
\usepackage{xcolor}
\usepackage{graphicx}
\usepackage{multirow}
\usepackage{flafter}
\usepackage{subcaption}
\usepackage[breakable]{tcolorbox}
\usepackage{xcolor, colortbl}
\usepackage{bm}
\usepackage{xparse}
\usepackage[capitalise,noabbrev]{cleveref}

\AtBeginDocument{%
  
}

\renewcommand\footnotetextcopyrightpermission[1]{}
\renewcommand{\arraystretch}{1.12}

\makeatletter
\renewcommand{\@maketitle}{%
  \begin{center}
    {\Large\bfseries \@title\par}
    \vspace{1.1em}
    {\normalsize\renewcommand{\arraystretch}{1.04}%
     \begin{tabular}{@{}c@{}}\@author\end{tabular}\par}
  \end{center}
  \vspace{0.6em}}
\renewenvironment{abstract}
  {\small\begin{list}{}{\setlength{\leftmargin}{1.5em}%
    \setlength{\rightmargin}{1.5em}\setlength{\topsep}{0pt}}%
    \item[]\centerline{\normalsize\bfseries \abstractname}\par\smallskip\noindent\ignorespaces}
  {\end{list}\vspace{0.5em}}
\makeatother
\ExplSyntaxOn
\NewDocumentCommand{\bidnotation}{m m m}{
  #1
  \tl_if_blank:nF {#2} { \sb{#2} }
  \tl_if_blank:nF {#3} { \sp{#3} }
}
\ExplSyntaxOff

\newcommand{\method}{LLM4Bid}
\newcommand{\auctionidx}{i}
\newcommand{\tickidx}{t}
\newcommand{\pasttickidx}{\tau}

\NewDocumentCommand{\numimpressions}{O{} O{}}{\bidnotation{N}{#1}{#2}}
\NewDocumentCommand{\horizon}{O{} O{}}{\bidnotation{T}{#1}{#2}}
\NewDocumentCommand{\budget}{O{} O{}}{\bidnotation{B}{#1}{#2}}
\NewDocumentCommand{\costtarget}{O{} O{}}{\bidnotation{C}{#1}{#2}}
\NewDocumentCommand{\bidvalue}{O{} O{}}{\bidnotation{v}{#1}{#2}}
\NewDocumentCommand{\marketprice}{O{} O{}}{\bidnotation{c}{#1}{#2}}
\NewDocumentCommand{\win}{O{} O{}}{\bidnotation{x}{#1}{#2}}
\NewDocumentCommand{\bid}{O{} O{}}{\bidnotation{b}{#1}{#2}}
\NewDocumentCommand{\pvalue}{O{} O{}}{\bidnotation{\mathit{pValue}}{#1}{#2}}

\NewDocumentCommand{\multiplier}{O{} O{}}{\bidnotation{\alpha}{#1}{#2}}
\NewDocumentCommand{\changeratio}{O{} O{}}{\bidnotation{r}{#1}{#2}}
\NewDocumentCommand{\expertadjustment}{O{} O{}}{\bidnotation{\delta}{#1}{#2}}

\NewDocumentCommand{\tickimpressions}{O{} O{}}{\bidnotation{\mathcal{I}}{#1}{#2}}
\NewDocumentCommand{\bidstate}{O{} O{}}{\bidnotation{s}{#1}{#2}}
\NewDocumentCommand{\history}{O{} O{}}{\bidnotation{\mathcal{H}}{#1}{#2}}
\NewDocumentCommand{\tickfeedback}{O{} O{}}{\bidnotation{f}{#1}{#2}}
\NewDocumentCommand{\policy}{O{} O{}}{\bidnotation{\pi}{#1}{#2}}
\NewDocumentCommand{\remainingbudget}{O{} O{\mathrm{rem}}}{\bidnotation{B}{#1}{#2}}

\NewDocumentCommand{\score}{O{} O{}}{\bidnotation{\mathit{Score}}{#1}{#2}}
\NewDocumentCommand{\reward}{O{} O{}}{\bidnotation{\mathit{Reward}}{#1}{#2}}
\NewDocumentCommand{\cpa}{O{} O{}}{\bidnotation{\mathit{CPA}}{#1}{#2}}
\NewDocumentCommand{\exceedanceratio}{O{} O{}}{\bidnotation{\mathit{ER}}{#1}{#2}}
\NewDocumentCommand{\noisehalfwidth}{O{} O{}}{\bidnotation{a}{#1}{#2}}
\NewDocumentCommand{\perturbationsd}{O{} O{}}{\bidnotation{\sigma}{#1}{#2}}

\title{Advancing Auto-bidding with Theory-Empowered LLMs}

\author{%
  Qingmao Yao$^{1}$, Qun Hu$^{2}$, Zhaohua Chen$^{2,4}$, Xinyu Zhang$^{2}$, Shiping Song$^{2}$\\[0.16em]
  Qianyu Zhu$^{2}$, Yang Tan$^{2}$, Dagui Chen$^{2}$, Jian Xu$^{2}$, Bo Zheng$^{2}$, Xiaotie Deng$^{1,3}$\\[0.6em]
  {\small $^{1}$Center on Frontiers of Computing Studies, School of Computer Science, Peking University}\\
  {\small $^{2}$Taobao \& Tmall Group of Alibaba}\\
  {\small $^{3}$Department of Computer Science, City University of Hong Kong}\\
  {\small $^{4}$Gaoling School of Artificial Intelligence, Renmin University of China}\\[0.65em]
  {\small\texttt{qmyao25@stu.pku.edu.cn}, \texttt{huqun.hu@alibaba-inc.com}}\\
  {\small\texttt{chenzhaohua.czh@alibaba-inc.com}, \texttt{zxy479640@alibaba-inc.com}}\\
  {\small\texttt{ssp439458@taobao.com}, \texttt{zhuqianyu.zqy@taobao.com}}\\
  {\small\texttt{tanyang.tan@alibaba-inc.com}, \texttt{dagui.cdg@alibaba-inc.com}}\\
  {\small\texttt{xiyu.xj@taobao.com}, \texttt{bozheng@alibaba-inc.com}, \texttt{xiaotie@pku.edu.cn}}
}
\date{}
\hypersetup{
  pdftitle={Advancing Auto-bidding with Theory-Empowered LLMs},
  pdfauthor={Qingmao Yao, Qun Hu, Zhaohua Chen, Xinyu Zhang, Shiping Song, Qianyu Zhu, Yang Tan, Dagui Chen, Jian Xu, Bo Zheng, Xiaotie Deng}
}

\begin{document}
\maketitle

\begin{abstract}

We propose LLM4Bid, an auto-bidding heuristic that uses only a general-purpose LLM to interpret the bidding environment and directly make numerical decisions online.
We provide the LLM with a decision context comprising three components: guidance derived from prior theoretical work on auto-bidding; recent bidding states, decisions, and outcomes; and empirical reference ranges for bidding decisions.
On AuctionNet, LLM4Bid achieves state-of-the-art performance and outperforms an expert-dependent baseline using the same LLM backbone, challenging the widely held view that LLMs lack the numerical precision needed for effective auto-bidding and suggesting that sufficient domain-specific guidance may be key to successful LLM bidding.
LLM4Bid also adapts better to unseen constraints than Decision Transformer, underscoring the potential of LLM reasoning to support adaptation to new bidding scenarios.
Further analysis indicates that theory guidance is the most influential of the three decision-context components. 
It helps the LLM make more selective, context-sensitive bidding decisions and take advantage of more valuable bidding opportunities.
In a 14-day production A/B test on Taobao, LLM4Bid increases GMV by 14.92\% while improving ROI by 5.75\% over the production state-of-the-art baseline, demonstrating its practical viability.
Together, these findings highlight the promise of theory-empowered general-purpose LLMs for online decision-making tasks.
\end{abstract}

\section{Introduction}
\label{sec:introduction}

In auto-bidding, an auto-bidder makes sequential bidding decisions
under a given auction mechanism to maximize a cumulative objective under global constraints.
Due to its succinct mathematical formulation and practical importance, auto-bidding has been extensively studied from both theoretical~\cite{aggarwal2019constraints,balseiro2019pacing,lucier2024autobidders} and empirical~\cite{he2021uscb,guo2024diffbid,yaoiterative} sides. 
The main difficulties in auto-bidding are two-fold:
(1) The auto-bidder cannot know others' exact bids before submitting
its own, nor can it precisely predict their future bids. 
(2) The auto-bidder often faces budget and cost-per-action (CPA) constraints, which bound its total cost and average cost per conversion, respectively, requiring a trade-off between current and future opportunities.

These difficulties highlight two core tasks in auto-bidding: the first is to \emph{diagnose the current environment}, and the second is to \emph{make bidding decisions according to the current environment}. 
Different auto-bidding paradigms address these tasks 
in completely different ways.  

To start with, theory-driven methods~\cite{zhang2014optimal,zhang2016feedback,chen2024throttling,balseiro2024field}
track low-dimensional statistics or variables to diagnose the auto-bidder's current environment, and apply a prespecified optimizer or controller to derive decisions. 
The performance of these algorithms relies heavily on structural assumptions about the environment. 
Therefore, from a generalization perspective, these performance guarantees cannot be directly extrapolated when the underlying assumptions fail in practice. 

On the other hand, learning-based methods on the empirical side, including reinforcement learning (RL) methods~\cite{cai2017rlb,he2021uscb,korenkevych2024offline} and generative methods~\cite{guo2024diffbid,li2025gas,mou2026pearl} like Decision Transformer~\cite{chen2021dt}, diagnose the environment using models trained on bidding experience.
Their bidding decisions also rely on these learned models.
Consequently, their generalization performance depends heavily on
the quality of the training data, including the coverage of bidding
instances and the alignment between the training distribution and
the distribution encountered in deployment~\cite{gao2025gave,yaoiterative}.
However, auto-bidding trajectories are high-dimensional, comprising
sequences of states, actions, and outcomes over a long decision horizon.
A finite set of training trajectories may provide only sparse
coverage of this space, while changing market conditions can further
shift the deployment distribution away from the training distribution.
Therefore, in practice, the model may encounter out-of-distribution
(OOD) bidding conditions, under which its performance may degrade.

Recently, with the rapid development of large language models (LLMs), researchers have
increasingly turned to their pretrained knowledge and reasoning
abilities to support generalization in auto-bidding by assisting
different parts of the bidding process, such as diagnosing the
environment~\cite{sembid2026}, making high-level
plans~\cite{lbm2026,aigbr12026}, and adjusting expert
decisions~\cite{rtbagent2025}.
We generally call these methods LLM-enhanced policies and defer the detailed discussion to Appendix~\ref{sec:related}. 
A common feature of these policies is to avoid letting general-purpose
LLMs directly make final numerical decisions, either by applying
domain-specific post-training~\cite{decisionllm2026,sage2026}
or by involving an additional optimizer or model.
These designs are motivated by the following common belief~\cite{sembid2026,rtbagent2025,lbm2026,aigbr12026,decisionllm2026,sage2026}. 

\vspace{0.5em}
\emph{\textbf{Common belief:} LLMs lack the numerical precision needed to achieve satisfactory bidding performance.}

\subsection{Validating Experiment}

To check how precise numerical decisions in the auto-bidding task need to be, we conduct a validating experiment. 
We compare the performance of our policy (to be introduced shortly)
with that of its perturbed versions. We construct perturbed versions by adding zero-mean uniform or Gaussian
noise to the bid multipliers, with the standard deviation (SD)
matched across the two noise distributions.
Detailed experiment settings are deferred to Sections~\ref{sec:overall} and \ref{sec:generalization}.
We define the \emph{relative perturbation standard deviation} as
the perturbation standard deviation divided by the mean unperturbed bid multiplier. 
We examine how this relative perturbation level affects the policy's
score, with results reported in Table~\ref{tab:noise}.

As shown, large perturbations substantially degrade performance.
However, at a relative perturbation standard deviation $\approx 4.5\%$,
uniform and Gaussian perturbations reduce the score by only
$3.42\%$ and $2.05\%$, respectively.
These results show that auto-bidding can tolerate moderate numerical
deviations with limited performance loss.

\begin{table}[tbp]
  \caption{Score under uniform and Gaussian perturbations.
    Multiples in the first column are relative to the smallest nonzero
    perturbation SD; percentages in parentheses show score changes
    from the clean policy.}
  \label{tab:noise}
  \centering
  \small
  \setlength{\tabcolsep}{6pt}
  \begin{tabular*}{0.78\linewidth}{@{\extracolsep{\fill}}ccc@{}}
    \toprule
    Rel. Perturbation SD & Uniform &
    Gaussian 
     \\
    \midrule
    0 & \multicolumn{2}{c}{135.26} \\
    0.45\% {\footnotesize($\times 1$)} & 135.08 {\footnotesize(\(-0.14\%\))} & 133.63 {\footnotesize(\(-1.21\%\))} \\
    2.25\% {\footnotesize($\times 5$)} & 133.12 {\footnotesize(\(-1.58\%\))} & 132.78 {\footnotesize(\(-1.83\%\))} \\
    \textbf{4.49\%} {\footnotesize($\times 10$)} & \textbf{130.64} {\footnotesize\textbf{(\(-3.42\%\))}} & \textbf{132.49} {\footnotesize\textbf{(\(-2.05\%\))}} \\
    8.98\% {\footnotesize($\times 20$)} & 125.98 {\footnotesize(\(-6.86\%\))} & 124.96 {\footnotesize(\(-7.62\%\))} \\
    13.47\% {\footnotesize($\times 30$)} & 117.91 {\footnotesize(\(-12.83\%\))} & 111.67 {\footnotesize(\(-17.44\%\))} \\
    \bottomrule
  \end{tabular*}
\end{table}

\subsection{Our Contributions}

The above finding that moderate numerical deviations cause limited
performance loss suggests that it is viable for a general-purpose LLM
to directly output actions in auto-bidding to achieve satisfactory performance.
The main question then shifts to the following: 

\vspace{0.5em}
\emph{\textbf{Main question:} What guidance do LLMs need to directly make strategically sound bidding decisions?}
\vspace{0.5em}

\noindent To address this question, we make the following contributions. 

\paragraph{Theory-empowered design of \method{}.}
A key requirement for auto-bidding is to correctly interpret
environment information for decision-making.
Bidding \emph{insights} from prior theoretical work can guide this
interpretation.
Accordingly, the central component of our prompt design is
\emph{theory guidance}, which translates these insights into explicit
bidding instructions.
This component includes general instructions such as maintaining a steady budget spending pace to balance current and future bidding opportunities~\cite{balseiro2019pacing,chen2024throttling} and monitoring cost-efficiency trends~\cite{feng2023ros}.
It also includes specific strategies concerning tight budget and CPA constraints. 
Also, our prompts include two other components: recent bidding states, decisions, and outcomes to provide the LLM with historical information that helps it apply theory guidance to the current bidding environment; 
and empirical reference ranges for the bid multiplier to discourage excessively high or low multiplier values.

\paragraph{SOTA performance.}
Across different protocols and settings on AuctionNet~\cite{auctionnet2024}, \method{} achieves state-of-the-art performance.
It also outperforms an expert-dependent baseline using the same LLM backbone, and performs better than Decision Transformer~\cite{chen2021dt} under unseen budget and CPA constraints.
These results suggest that \method{} can directly make strategically sound bidding decisions and adapt to unseen constraints without an expert policy or bidding-specific policy training.
A 14-day A/B test on Taobao further shows that \method{} increases GMV (gross merchandise value, by 14.92\%), transaction counts (by 7.17\%), ROI (the ratio between GMV and ad spend, by 5.75\%), and target attainment (by 1.12 percentage points) over the SOTA production baseline.

\paragraph{Mechanism analysis.}
We conduct a comprehensive study of the mechanisms underlying \method{}.
We quantify the contributions of the three components to performance using the Shapley value from cooperative game theory~\cite{shapley1953value}.
Theory guidance contributes the largest share of the performance gain over the base prompt (about 40\%), followed by recent bidding history (about 33\%) and empirical reference ranges (about 27\%).
This highlights the importance of bidding insights in connecting environment interpretation with decision-making.
Finally, statistical evidence and a case study
illustrate that theory guidance makes LLM bidding more selective and context-sensitive, and helps LLMs capture better bidding opportunities.

\section{Preliminaries}
\label{sec:problem}

In this section, we introduce the environment that an auto-bidder faces. 
We formulate the online auto-bidding problem, introduce the optimal
offline bidding form when auction information is known in advance,
and explain its use in practical tick-level bidding.

\paragraph{Problem formulation.}

We consider an 
auto-bidder bidding on behalf of an advertiser over a campaign
with \(\numimpressions\) impression opportunities arriving sequentially, indexed by
\(\auctionidx\in\{1,\ldots,\numimpressions\}\). 
In practice, \(\numimpressions\) may vary across campaigns and is not known in advance.
Let \(\bidvalue[\auctionidx]\ge 0\) denote the predicted impression value, and \(\marketprice[\auctionidx]\) the
advertiser's cost 
of acquiring impression \(\auctionidx\), 
which is determined by the
other bidders' bids and the auction mechanism.
When impression \(\auctionidx\) arrives, the auto-bidder observes its predicted value \(\bidvalue[\auctionidx]\) and available feedback from past auctions, 
while the competing bid and future impressions are unknown.
It then selects a bid \(\bid[\auctionidx]\) for this impression.

In a single-slot second-price auction, \(\marketprice[\auctionidx]\) is the highest bid from the
other bidders for impression \(\auctionidx\). The auto-bidder wins impression \(\auctionidx\)
and pays \(\marketprice[\auctionidx]\) if its bid \(\bid[\auctionidx]\) exceeds \(\marketprice[\auctionidx]\).
Let \(\win[\auctionidx]=\mathbf{1}\{\bid[\auctionidx]>\marketprice[\auctionidx]\}\) indicate whether the 
auto-bidder wins impression \(\auctionidx\).
Thus, the auto-bidder acquires predicted value \(\win[\auctionidx] \bidvalue[\auctionidx]\) for its advertiser and pays
\(\win[\auctionidx] \marketprice[\auctionidx]\).

Let \(\budget>0\) be the campaign's total budget and \(\costtarget>0\) the cost-per-value target.
Following the constrained bidding framework~\cite{aggarwal2019constraints,he2021uscb}, the auto-bidder selects bids \(\{\bid[\auctionidx]\}\) to maximize total value subject to budget and cost-per-value constraints:
\begin{equation}
\begin{aligned}
\max_{\{\bid[\auctionidx]\ge0\}}\quad
&\sum_{\auctionidx=1}^{\numimpressions}\win[\auctionidx] \bidvalue[\auctionidx],
\quad \text{where } \win[\auctionidx]=\mathbf{1}\{\bid[\auctionidx]>\marketprice[\auctionidx]\},\\
\text{s.t.}\quad
&\sum_{\auctionidx=1}^{\numimpressions}\win[\auctionidx] \marketprice[\auctionidx]\le \budget,\\
&\sum_{\auctionidx=1}^{\numimpressions}\win[\auctionidx] \marketprice[\auctionidx]
 \le \costtarget\sum_{\auctionidx=1}^{\numimpressions}\win[\auctionidx] \bidvalue[\auctionidx].
\end{aligned}
\label{eq:constrained-bidding}
\end{equation}
There are different ways to interpret a cost-per-value target.
When \(\bidvalue[\auctionidx]\) represents predicted conversions per impression,
\(\costtarget\) is the cost-per-action (CPA) target.
When \(\bidvalue[\auctionidx]\) represents predicted monetary value, the
cost-per-value constraint can equivalently be written as
\(\sum_{\auctionidx}\win[\auctionidx]\bidvalue[\auctionidx]
\ge (1/\costtarget)\sum_{\auctionidx}\win[\auctionidx]\marketprice[\auctionidx]\),
where \(1/\costtarget\) is known as the minimum return-on-spend (ROS) target.
In this work, we primarily focus on auto-bidding with budget and CPA
constraints, and extend our method to a target-ROS setting in the production A/B test.

\paragraph{Optimal offline bidding.}
In the offline version of Eq.~\eqref{eq:constrained-bidding}, 
we assume that the complete
sequence of impression values \(\bidvalue[\auctionidx]\) and competing bids \(\marketprice[\auctionidx]\) is known
before bidding. 
As given by \citet{aggarwal2019constraints,he2021uscb}, the optimal offline bidding form is:
\begin{equation}
  \bid[\auctionidx][*] = \multiplier[][*]\bidvalue[\auctionidx].
  \label{eq:optimal-bid}
\end{equation}
Here, \(\multiplier[][*]\) is a scalar multiplier shared across impressions.
This 
succinct optimal offline bidding form motivates using a single multiplier
to control bidding intensity online.

\paragraph{Sequential multiplier control.}
In practice, the auto-bidder operates online: it submits bids as impressions arrive, 
without knowing competing bids or future impression values.
Some models in previous work allow the auto-bidder to adjust its bid multiplier at the auction level, using feedback from past auctions~\cite{balseiro2019pacing,balseiro2024field}.
However, at industrial scale, running the policy separately for every impression
is computationally unacceptable. 
A common solution is to divide the
campaign into \(\horizon\) decision ticks and update the bid multiplier
once per tick~\cite{he2021uscb,lbm2026}.
For example, a one-day campaign with \(\horizon=48\) or \(96\) 
ticks corresponds
to a multiplier update every 30 or 15 minutes, respectively.
All impressions \(\auctionidx\in\tickimpressions[\tickidx]\) arriving
between tick \(\tickidx\) and tick
\(\tickidx+1\) share 
an identical 
bid multiplier \(\multiplier[\tickidx]\).

To formalize tick-level decisions, let \(\bidstate[\tickidx]\) represent
the observations available at the start of tick \(\tickidx\), including remaining time, remaining budget,
current CPA relative to its target, and available information about
predicted impression values.
The history at tick \(\tickidx\) is
\(\history[\tickidx]=\bigl[(\bidstate[\pasttickidx],
\multiplier[\pasttickidx],\tickfeedback[\pasttickidx])\bigr]_{\pasttickidx=1}^{\tickidx-1}\),
where \(\multiplier[\pasttickidx]\) is the multiplier used in tick
\(\pasttickidx\), and \(\tickfeedback[\pasttickidx]\) represents the available
feedback from that tick, including auction win/loss outcomes, costs, and realized values.
A policy \(\policy[\tickidx]\) selects a nonnegative multiplier using the current observations and history.
Combining this choice with the offline bidding form in Eq.~\eqref{eq:optimal-bid}, we obtain the bids within tick \(\tickidx\): 
\begin{equation}
  \bid[\auctionidx]=\multiplier[\tickidx]\bidvalue[\auctionidx],\quad
  \multiplier[\tickidx]=\policy[\tickidx](\bidstate[\tickidx],\history[\tickidx]),
  \quad \auctionidx\in\tickimpressions[\tickidx].
  \label{eq:bid-multiplier}
\end{equation}
We define the change ratio
\(\changeratio[\tickidx](\bidstate[\tickidx],\history[\tickidx])\)
to represent the relative bid adjustment at tick \(\tickidx\). 
Let \(\multiplier[0]>0\) denote the initial bid multiplier.
For \(\tickidx\ge1\), we have
\(\multiplier[\tickidx] = \multiplier[\tickidx-1]
\changeratio[\tickidx](\bidstate[\tickidx],\history[\tickidx])\).
Based on industrial experience, the change ratio is commonly restricted to
\([0.8,1.2]\) or \([0.9,1.1]\) to limit each update, thereby limiting abrupt multiplier changes
and maintaining bidding stability.

\section{The \method{} Heuristic}
\label{sec:method}

\begin{figure}[tbp]
  \centering
  \includegraphics[width=0.81\linewidth]{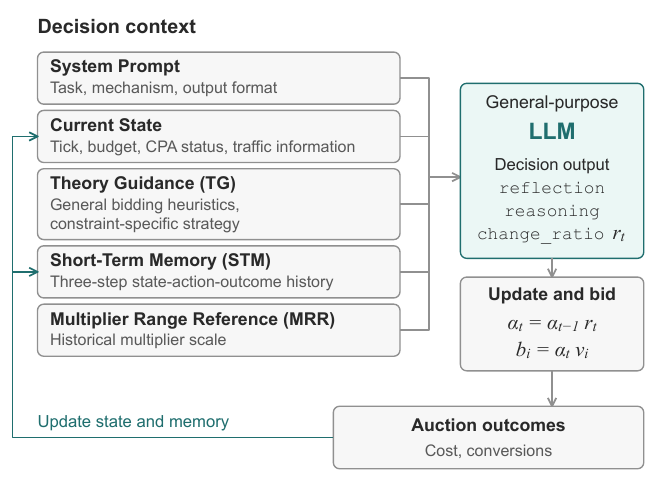}
  \caption{\method{}: five prompt components inform a bounded bid adjustment;
  auction outcomes update the state and memory for the next tick.}
  \label{fig:framework}
\end{figure}

\method{} is a theory-empowered auto-bidding heuristic 
that uses a well-guided 
general-purpose
LLM to reason about bidding conditions and adjust the bid multiplier.
In this work, we combine current observations, recent decision feedback,
bidding heuristics, and industrial experience into a decision context. 
Given this context, the LLM reflects on previous decisions and reasons about the next adjustment, then directly outputs a bounded change ratio that updates the multiplier. 
Figure~\ref{fig:framework} summarizes this process.

\subsection{Theory-Empowered Decision Context}
\label{sec:decision-context}

As shown in Figure~\ref{fig:framework}, we construct the decision
context from a base prompt containing the system prompt and current state,
augmented by three components: Theory Guidance (TG), Short-Term Memory
(STM), and Multiplier Range Reference (MRR).
The system prompt specifies the bidding task, auction mechanism,
metric definitions, and output format.
The current state supplies
the current tick index, remaining budget, spending pace, 
\emph{CPA status}, \emph{traffic information}, and the latest-tick multiplier and \emph{outcomes}.
Here, 
CPA status refers to the cumulative CPA relative to its target,
traffic information summarizes available information about impression
opportunities, such as their average predicted value and estimated volume,
and outcomes refer to the tick's total cost and conversions.
We next describe the three major components of the decision context.
The full prompt is provided in
Appendix~\ref{app:full-prompt}.

\paragraph{Theory guidance.}
Theory Guidance (TG) combines general bidding heuristics with 
strategies for two common constraint regimes: low budgets and tight CPA
targets.
We express insights from theoretical work on online bidding with constraints
as qualitative decision criteria for the LLM.
In the budget-only setting, \citet{balseiro2019pacing} 
adjust the pacing parameter using expenditure feedback, while
\citet{chen2024throttling} use estimated costs to regulate
auction participation against a target expenditure rate.
We translate this feedback principle into instructions to assess spending
progress against the remaining time and traffic volume, and to consider whether
budget consumption should accelerate or slow down.
With CPA constraints, \citet{feng2023ros} adjust bids using
accumulated value--cost feedback.
This motivates asking the LLM to examine CPA pressure and recent
cost-efficiency trends when assessing whether a higher multiplier would
acquire worthwhile additional impressions.
Here, cost efficiency refers to the value per unit cost. 
Following \citet{balseiro2024field} on coordinating budget
and ROS control, the prompt asks the LLM to jointly weigh these pacing
and cost-efficiency assessments when choosing the direction and magnitude
of the next adjustment.

We further supplement these heuristics with strategies for two constraint regimes.
We use the median budget and CPA settings in the benchmark as thresholds
for activating the low-budget and tight-CPA strategies, respectively.
For low budgets, the prompt prioritizes cost efficiency, tolerates early
underspending, and discourages multiplier increases when cost feedback is absent at
an already high multiplier or spending pace accelerates rapidly.
For tight CPA targets, the prompt asks the LLM to seek cost-efficient spending
recovery when spending is behind schedule and high-value traffic is available,
even if CPA currently exceeds its target. %

\paragraph{Short-term memory.}
Short-term memory (STM) provides a three-step state--action--outcome
history, pairing each pre-decision state and chosen change ratio
with its outcome.
We choose this three-step window to balance recent feedback coverage and
prompt length.
In Appendix~\ref{app:stm-window}, we compare performance across different STM window lengths.
We further compute the average value and cost of won impressions.
Their ratio measures recent cost efficiency, complementing the cumulative CPA status.
We ask the LLM to reflect on recent decisions and outcomes
and assess whether its multiplier adjustments achieved their intended effects.

\paragraph{Multiplier range reference.}
Multiplier range reference (MRR) provides a coarse advertiser-specific range of \(\multiplier\) from
historical data to indicate the multiplier's operating scale. It serves as a soft
reference for the LLM, instead of a hard bound on the multiplier.

\subsection{Decision Output}
\label{sec:relative-control}

For action output, we ask the LLM to choose a change ratio instead of an
absolute multiplier. This interface gives the action an explicit directional
meaning: \(\changeratio[\tickidx]>1\) increases bidding intensity,
\(\changeratio[\tickidx]<1\) decreases it, and \(\changeratio[\tickidx]=1\)
holds it unchanged. Adjustment magnitude is expressed on a common
percentage scale across different multiplier levels.
The system prompt specifies these meanings, the multiplier update rule,
and the admissible range. At tick \(\tickidx\), we update the multiplier as
\begin{equation}
  \multiplier[\tickidx] = \multiplier[\tickidx-1]\changeratio[\tickidx], \quad
  \changeratio[\tickidx] \in [0.9, 1.1].
  \label{eq:relative}
\end{equation}
We adopt the narrower \([0.9,1.1]\) range described in
Section~\ref{sec:problem}, allowing the LLM to choose both direction and
magnitude within a \(\pm10\%\) adjustment per tick. This relative-change bound
promotes gradual multiplier updates and limits the influence of extreme
single-step adjustments on the subsequent bidding trajectory.

To improve decision quality, we further require the LLM to reflect and
reason before producing the change ratio. 
As such, 
each response is a JSON object with three
ordered fields:
\texttt{reflection}, which assesses recent decisions and outcomes;
\texttt{reasoning}, which weighs current trade-offs for the next adjustment; and
\texttt{change\_ratio}, which specifies \(\changeratio[\tickidx]\).
We apply the change ratio using Eq.~\eqref{eq:relative} and execute the auction tick.
The resulting costs, conversions, updated CPA, and statistics for won
impressions enter the next decision context.

\section{Experiments}
\label{sec:experiments}

In this section, we comprehensively evaluate \method{} on AuctionNet and in a 14-day production
A/B test on Taobao.
We further examine expert dependence, constraint adaptation,
bid adjustment range and granularity, and performance--efficiency
trade-offs across LLMs.

\begin{table}[tbp]
  \caption{Performance on AuctionNet-online (mean $\pm$ sample SD over
  seven episodes); RL and generative baseline results are taken from ISGE~\cite{yaoiterative}. Bold and gray shading mark the best and second-best
  results per row. }
  \label{tab:online-main}
  \centering
  \footnotesize
  \setlength{\tabcolsep}{3pt}
  \renewcommand{\arraystretch}{1.24}
  \resizebox{\textwidth}{!}{%
  \begin{tabular}{ll*{7}{c}}
    \toprule
    \multirow{2}{*}{Setting} & \multirow{2}{*}{Metric} &
    \multicolumn{2}{c}{Theory-driven} & \multicolumn{2}{c}{RL} &
    \multicolumn{2}{c}{Generative} & LLM heuristic\\
    \cmidrule(lr){3-4}\cmidrule(lr){5-6}\cmidrule(lr){7-8}\cmidrule(lr){9-9}
    & & PID & LP & BCQ & CQL & DiffBid & DT & \textbf{\method{}}\\
    \midrule
    \multirow{3}{*}{\shortstack[l]{AuctionNet-\\online-dense}}
      & Score $\uparrow$       & $96.3 \pm 3.7$   & \cellcolor{black!10}$114.1 \pm 4.4$  & $96.3 \pm 0.5$   & $106.8 \pm 6.0$   & $102.0 \pm 3.5$  & $110.8 \pm 6.4$   & \cellcolor{yellow!15}$\mathbf{135.9 \pm 4.5}$\\
      & Reward $\uparrow$      & \cellcolor{black!10}$217.8 \pm 3.7$  & $160.6 \pm 3.6$  & $214.6 \pm 2.2$  & $202.0 \pm 10.2$  & $208.3 \pm 4.4$  & $193.2 \pm 8.2$   & \cellcolor{yellow!15}$\mathbf{246.6 \pm 4.0}$\\
      & ER $\downarrow$   & $62.1 \pm 3.2\%$ & \cellcolor{black!10}$43.8 \pm 17.7\%$ & $49.7 \pm 1.7\%$ & $46.9 \pm 1.8\%$  & $74.9 \pm 6.8\%$ & $44.0 \pm 2.6\%$  & \cellcolor{yellow!15}$\mathbf{42.9 \pm 2.7\%}$\\
    \midrule
    \multirow{3}{*}{\shortstack[l]{AuctionNet-\\online-sparse}}
      & Score $\uparrow$       & $18.6 \pm 0.5$   & $20.1 \pm 1.0$   & \cellcolor{black!10}$21.8 \pm 0.9$   & $17.5 \pm 1.2$    & $20.5 \pm 1.1$   & $19.4 \pm 1.1$    & \cellcolor{yellow!15}$\mathbf{22.8 \pm 1.0}$\\
      & Reward $\uparrow$      & $28.2 \pm 0.4$   & \cellcolor{black!10}$29.2 \pm 0.8$   & $26.1 \pm 0.9$   & $25.5 \pm 1.0$    & $27.6 \pm 0.8$   & $26.9 \pm 1.5$    & \cellcolor{yellow!15}$\mathbf{29.8 \pm 0.8}$\\
      & ER $\downarrow$   & $27.2 \pm 2.8\%$ & $21.1 \pm 3.8\%$  & $11.0 \pm 9.2\%$ & $31.6 \pm 17.0\%$ & \cellcolor{black!10}$10.8 \pm 2.9\%$ & $19.2 \pm 12.2\%$ & \cellcolor{yellow!15}$\mathbf{10.6 \pm 3.9\%}$\\
    \bottomrule
  \end{tabular}}
\end{table}

\begin{table}[tbp]
  \caption{Performance on AuctionNet-offline. \method{} results are
  mean $\pm$ sample SD over five repeated runs; baselines are published results.
  Bold and gray shading mark the best and second-best results per row.}
  \label{tab:offline-main}
  \centering
  \scriptsize
  \setlength{\tabcolsep}{1.45pt}
  \medmuskip=2mu
  \renewcommand{\arraystretch}{1.42}
  \resizebox{\textwidth}{!}{%
  \begin{tabular}{ll*{15}{c}}
    \toprule
    \multirow{2}{*}{Setting} & \multirow{2}{*}{Metric} &
    \multicolumn{4}{c}{RL} & 
    \multicolumn{7}{c}{Generative} & 
    \multicolumn{3}{c}{LLM-enhanced} & LLM heuristic\\
    \cmidrule(lr){3-6}\cmidrule(lr){7-13}\cmidrule(lr){14-16}\cmidrule(lr){17-17}
    & & USCB & BCQ & CQL & IQL & DiffBid & DT & CBD & GAS & GAVE & PRO-Bid & GRAD & LBM & AIGB-R1 & SAGE & \textbf{\method{}}\\
    \midrule
    \multirow{2}{*}{\shortstack[l]{AuctionNet-\\offline-dense}}
      & Score $\uparrow$  & 157 & 321 & 171 & 281 & 260 & 334 & 298 & 359 & 376 & 372 & 372 & $348\pm2.3$ & \cellcolor{black!10}$385.0\pm3.6$ & 349 & \cellcolor{yellow!15}$\mathbf{387.0\pm3.2}$\\
      & Reward $\uparrow$ & 267 & 321 & 336 & 322 & 319 & 371 & 374 & 391 & \textemdash{} & 390 & \textemdash{} & $382\pm3.3$ & \cellcolor{black!10}404.0 & 371 & \cellcolor{yellow!15}$\mathbf{419.4\pm3.4}$\\
    \midrule
    \multirow{2}{*}{\shortstack[l]{AuctionNet-\\offline-sparse}}
      & Score $\uparrow$  & 17.5  & 31.1  & 22.2  & 30.0  & 25.1  & 31.1  & 37.0  & 36.1  & 37.2  & 38.1  & 37.4  & $33.4\pm0.2$ & \cellcolor{black!10}$39.0\pm0.4$ & 35.8 & \cellcolor{yellow!15}$\mathbf{39.5\pm1.4}$\\
      & Reward $\uparrow$ & 28.5  & 31.1  & 30.2  & 36.0  & 31.5  & 33.8  & \cellcolor{black!10}40.7  & 38.9  & \textemdash{} & 40.5  & \textemdash{} & $38.5\pm0.3$ & \textemdash{} & 38.3 & \cellcolor{yellow!15}$\mathbf{41.7\pm1.0}$\\
    \bottomrule
  \end{tabular}}
\end{table}

\subsection{Performance on AuctionNet}
\label{sec:overall}

\paragraph{Benchmarks and metrics.}
We evaluate on the industrial-scale AuctionNet benchmark~\cite{auctionnet2024}
under two complementary protocols, denoted by the suffixes -online and -offline.
In AuctionNet-online, competing agents dynamically compute their bids
using PID, LP, and RL policies during evaluation~\cite{yaoiterative},
testing a policy's ability to adapt to changing competition while
managing budget and CPA constraints.
In contrast, AuctionNet-offline uses competitor bids fixed in advance from historical auction logs~\cite{lbm2026}, enabling lightweight policy evaluation without simulating competing agents. 
For both protocols, the suffixes -dense and -sparse denote settings with higher and lower predicted conversion probabilities, respectively.
Detailed configurations of these settings are provided in Appendix~\ref{app:implementation}.

There are three metrics in consideration. 
The primary metric is \[\score=\reward \cdot \min\{1,(\costtarget/\cpa)^2\},\] where \(\reward\) represents total conversions, \(\cpa\) is the achieved CPA, and \(\costtarget\) is its target~\cite{yaoiterative}.
We also report the CPA exceedance ratio: \(\exceedanceratio=\cpa/\costtarget-1,\) where \(\exceedanceratio\leq0\) indicates no exceedance.
\(\score\) and \(\reward\) should be maximized and \(\exceedanceratio\) should be minimized.
We report the two protocols separately because their evaluation environments and absolute scores are not directly comparable.

\paragraph{Baselines.}
We compare \method{} with three baseline families: theory-driven methods
(PID~\cite{zhang2016feedback} and LP~\cite{aggarwal2019constraints}),
learning-based policies, and LLM-enhanced policies
(LBM~\cite{lbm2026}, AIGB-R1~\cite{aigbr12026}, and SAGE~\cite{sage2026}).
The learning-based group includes RL (USCB~\cite{he2021uscb},
BCQ~\cite{fujimoto2019bcq}, CQL~\cite{kumar2020cql}, and
IQL~\cite{kostrikov2022iql}) and generative auto-bidding
(DT~\cite{chen2021dt}, DiffBid~\cite{guo2024diffbid},
CBD~\cite{li2025cbd}, GAS~\cite{li2025gas}, GAVE~\cite{gao2025gave},
PRO-Bid~\cite{wu2026probid}, and GRAD~\cite{lei2026grad}).
For the online protocol, we select representative theory-driven and learning-based methods as baselines.
We evaluate PID and LP and adopt the remaining baseline results from ISGE~\cite{yaoiterative}. 
The lightweight offline protocol is widely used in recent auto-bidding studies,
allowing us to position \method{} against a broader set of recent SOTA auto-bidding variants.
We adopt published baseline results from their original papers.
We use Claude Opus~4.6 as \method{}'s default backbone in the AuctionNet experiments.

\paragraph{Evaluation settings.}
\label{sec:llm-use}
Each bidding episode spans 48 decision ticks and involves 48 advertisers with different budgets and CPA targets.
For the main comparisons, we evaluate each policy by controlling one
advertiser at a time and completing full episodes for each of the 48 advertisers.
We follow the benchmark settings used by the corresponding baselines.
On AuctionNet-online, we evaluate each advertiser over seven episodes,
each with a different random seed for the auction environment.
On AuctionNet-offline, we evaluate each advertiser on the same episode across five repeated runs.
More details are deferred to Appendix~\ref{app:implementation}.

\paragraph{Benchmark performance.}
We report the mean and sample standard deviation across episodes for AuctionNet-online (Table~\ref{tab:online-main})
and across repeated runs for AuctionNet-offline (Table~\ref{tab:offline-main}).
On AuctionNet-online, \method{} achieves the highest mean score in both traffic settings, exceeding the strongest baseline by \textbf{19.1\%} in the dense setting and \textbf{4.6\%} in the sparse setting.
It also achieves the highest reward and lowest mean exceedance ratio in each setting, indicating that
the conversion gains do not come at the expense of CPA control. 
\method{} also matches the SOTA methods on AuctionNet-offline. 
Its mean scores of 387.0 and 39.5 are comparable to AIGB-R1's 385.0 and 39.0 in dense and sparse traffic, respectively. 
Together, these results show that \method{} is competitive with
representative auto-bidding methods and recent SOTA methods, without
bidding-specific policy training or a separate numerical executor.

\subsection{Expert Dependence and Constraint Adaptation}
\label{sec:generalization}

We first study whether an expert policy can facilitate numerical
bidding decisions by the LLM, and then compare \method{} with a representative learning-based method
in their adaptability to unseen budget and CPA constraints.

\paragraph{Remark on subsequent evaluations.}
\label{remark_on_evaluation}
For the remaining AuctionNet experiments in this section and the
mechanism analyses reported in Section~\ref{sec:analysis}, we use
AuctionNet-online to evaluate bidding performance under
dynamic competition.
To limit evaluation cost, unless otherwise specified, we evaluate
12 advertisers spanning low, medium, and high budgets over four
episodes each in the dense setting and report the average results.
We use expected conversions, computed by summing predicted conversion
probabilities over acquired impressions, to reduce evaluation variance.
Under this setup, the default configuration of \method{} achieves
a reference score 
of 135.26.
The perturbation experiment in the introduction
(Table~\ref{tab:noise}) uses the same evaluation setup.

\subsubsection{Comparison with Expert-Dependent LLM Bidding}
\label{sec:expert-anchor}

We compare \method{} with an RTBAgent-style heuristic~\cite{rtbagent2025},
in which an LLM adjusts the bid multiplier produced by an expert policy.
Using LP as the expert policy, the final multiplier is
\(
  \multiplier[\tickidx] =
  \multiplier[\tickidx][\mathrm{LP}]
  (1+\expertadjustment[\tickidx][\mathrm{LLM}]),
\)
where \(\expertadjustment[\tickidx][\mathrm{LLM}] \in [-0.5, 0.5]\) 
is the relative
adjustment selected by the LLM.
Our main comparison is with LP+Claude Opus~4.6, which uses the same LLM backbone and decision-context components as \method{}.
Its output instructions instead ask the LLM to adjust the
LP-produced multiplier, following RTBAgent's expert-dependent
decision structure.
We additionally include LP-only and LP+Qwen Turbo, with the latter serving as a small LLM counterpart to RTBAgent's configuration.

\begin{table}[htbp]
  \caption{\method{} versus LP-based baselines. Relative changes are
  measured against \method{}.}
  \label{tab:expert-anchor}
  \centering
  \small
  \setlength{\tabcolsep}{6pt}
  \begin{tabular*}{0.78\linewidth}{@{\extracolsep{\fill}}lrr@{}}
    \toprule
    Policy & Score & Rel. diff.\\
    \midrule
    LP-only & 116.85 & \(-13.61\%\)\\
    LP+Qwen Turbo & 117.03 & \(-13.48\%\)\\
    LP+Claude Opus 4.6 & 130.08 & \(-3.83\%\)\\
    \midrule
    \method{} (Claude Opus 4.6) & \textbf{135.26} & -\\
    \bottomrule
  \end{tabular*}
\end{table}

Table~\ref{tab:expert-anchor} shows that LP+Claude improves
the score from 116.85 with LP-only to 130.08.
However, it remains \textbf{3.83\% below \method{}} (135.26),
which uses the same Claude backbone without relying on an expert policy.
This comparison shows that the LLM can do more than refine
an expert action: in \method{}, it forms a stronger bidding
policy directly from state, feedback, and guidance.
We therefore question the need to rely on an expert policy
when a general-purpose LLM is equipped with a
theory-empowered decision context.

\subsubsection{Adaptation to Unseen Constraints}
\label{sec:constraint-shift}

We evaluate the generalization performance of \method{} under unseen budget and CPA constraints by comparing it with a fixed Decision Transformer (DT) policy. 
DT is a representative generative auto-bidding policy whose backbone underlies subsequent methods~\cite{gao2025gave,li2025gas,lbm2026,aigbr12026}.
We select advertisers X and Y with contrasting original configurations:
the tightest CPA target (\(\budget=4800,\costtarget=6\)) and
the lowest budget (\(\budget=2000,\costtarget=13\))
among all benchmark advertisers, respectively.
Here, \(\budget\) and \(\costtarget\) denote the budget and CPA target, respectively. 
For each advertiser, we evaluate its original budget--CPA configuration
and two unseen constraint settings: a low budget with a tight CPA target
(\(\budget=2000,\costtarget=6\)), and the other advertiser's original
budget--CPA configuration. 
For each configuration, we evaluate both policies over four episodes on AuctionNet-online-dense
and report their mean scores in \cref{tab:constraint-shift}.
DT is trained under each advertiser's original configuration and kept fixed under the shifts;
\method{} receives no bidding-specific training.
In the unseen constraint settings, both methods receive the new budget and CPA targets at inference time.

\begin{table}[htbp]
  \caption{Score under original and unseen constraints. In the original settings, advertiser X has a tight CPA target (blue) and advertiser Y has a low budget (orange). Gains are relative to DT.}
  \label{tab:constraint-shift}
  \centering
  \small
  \setlength{\tabcolsep}{5pt}
  \definecolor{constraintAdvertiserA}{RGB}{230,243,252}
  \begin{tabularx}{0.96\linewidth}{@{}lc*{3}{>{\raggedleft\arraybackslash}X}@{}}
    \toprule
    Evaluation setting & (Budget, CPA) & DT & \method{} & Gain\\
    \midrule
    \multicolumn{5}{@{}l}{\textit{Original constraints}}\\
    \rowcolor{constraintAdvertiserA}
    (X), Tight CPA target & \((4800,6)\) & 67.00 & \textbf{85.33} & 27.36\%\\
    \rowcolor{orange!8}
    (Y), Low budget & \((2000,13)\) & 140.57 & \textbf{170.64} & 21.39\%\\
    \midrule
    \multicolumn{4}{@{}l}{Average gain (original)} & \textbf{24.4\%}\\
    \midrule
    \multicolumn{5}{@{}l}{\textit{Unseen constraints}}\\
    \rowcolor{constraintAdvertiserA}
    (X), Budget reduced & \((2000,6)\) & 33.80 & \textbf{54.86} & 62.31\%\\
    \rowcolor{constraintAdvertiserA}
    (X), Swapped configuration & \((2000,13)\) & 136.97 & \textbf{165.24} & 20.63\%\\
    \addlinespace[2pt]
    \rowcolor{orange!8}
    (Y), CPA target tightened & \((2000,6)\) & 40.55 & \textbf{68.53} & 68.98\%\\
    \rowcolor{orange!8}
    (Y), Swapped configuration & \((4800,6)\) & 79.38 & \textbf{106.76} & 34.49\%\\
    \midrule
    \multicolumn{4}{@{}l}{Average gain (unseen)} & \textbf{46.6\%}\\
    \bottomrule
  \end{tabularx}
\end{table}

As shown in Table~\ref{tab:constraint-shift},
\method{} outperforms DT in every tested setting. 
The average relative score gain is \textbf{46.6\%} under unseen constraints, compared with \textbf{24.4\%} under the original constraints.
These results demonstrate that \method{} exhibits stronger adaptation
to unseen budget and CPA constraints than DT.

\subsection{Bid Adjustment Range and Granularity}
\label{sec:granularity}

We examine whether \method{} retains its performance with coarse adjustment choices and how this depends on per-tick relative-change bounds.
We vary the range and granularity of change ratios, then test direct multiplier outputs with and without a relative-change bound (Table~\ref{tab:action-control}).

Five equally spaced change ratios, \(\{0.9,0.95,1.0,1.05,1.1\}\), achieve a score of 135.05 versus 135.26 for continuous control, a decrease of only \textbf{0.16\%}.
All three discrete adjustment sets (3, 5, and 9 levels) within \([0.9,1.1]\) remain within 1.5\% of the continuous reference, demonstrating tolerance to coarse adjustment choices over this local range.
Widening the range to \([0.8,1.2]\) reduces score at every tested granularity, including continuous control.
The adjustment range therefore matters even when fine-grained adjustment choices are available.

\begin{table}[htbp]
  \caption{Effect of bid adjustment range and granularity. Relative
  changes use continuous $[0.9,1.1]$ control as the reference.}
  \label{tab:action-control}
  \centering
  \small
  \setlength{\tabcolsep}{5pt}
  \begin{tabular*}{0.9\linewidth}{@{\extracolsep{\fill}}lrrrr@{}}
    \multicolumn{5}{c}{\textbf{(a) Change ratios: range and granularity}}\\[2pt]
    \toprule
    Output setting & Continuous & 3 levels & 5 levels & 9 levels\\
    \midrule
    Change ratio $\in [0.9,1.1]$ &
    135.26 & 133.49 & 135.05 & 133.32\\
    & (0.00\%) & (\(-1.31\%\)) & (\(-0.16\%\)) & (\(-1.44\%\))\\[1pt]
    Change ratio $\in [0.8,1.2]$ &
    128.99 & 124.72 & 129.06 & 129.66\\
    & (\(-4.64\%\)) & (\(-7.79\%\)) & (\(-4.58\%\)) & (\(-4.14\%\))\\
    \bottomrule
  \end{tabular*}
  
  \par\medskip
  
  \begin{tabular*}{0.9\linewidth}{@{\extracolsep{\fill}}llrr@{}}
    \multicolumn{4}{c}{\textbf{(b) Direct multiplier: effect of relative-change bounds}}\\[2pt]
    \toprule
    Output setting & Relative-change bound & Score & Rel. diff.\\
    \midrule
    \multirow{2}{*}{Direct multiplier} & Unrestricted & 119.85 & \(-11.39\%\)\\
    & Prompted $[0.9, 1.1]$ & 131.86 & \(-2.52\%\)\\
    \bottomrule
  \end{tabular*}
\end{table}

Relative-change bounds improve performance when the LLM directly outputs \(\multiplier[\tickidx]\) (Table~\ref{tab:action-control}(b)).
Without a relative-change bound, direct multiplier output achieves a score of 119.85, or 11.39\% below the reference.
Adding only the prompt requirement \(\multiplier[\tickidx]/\multiplier[\tickidx-1]\in[0.9,1.1]\) raises score to 131.86 and reduces the gap to 2.52\%.
These results show that \method{} tolerates coarse adjustment choices, while relative-change bounds help preserve performance across both relative and direct multiplier outputs.

\subsection{Performance and Efficiency Across LLMs}
\label{sec:model-efficiency}

We compare LLM backbones and thinking modes under the same policy interface to assess the trade-off between bidding performance and inference cost. 
Latency and token counts are averaged per call; 
all configurations use approximately \(1{,}910\) input tokens. 
We report output-token usage to quantify inference cost, since API prices differ across providers.

\begin{table}[htbp]
  \caption{Score and per-call inference cost across LLMs. Parentheses
  show score changes relative to Claude Opus~4.6.}
  \label{tab:model-efficiency}
  \centering
  \small
  \setlength{\tabcolsep}{5pt}
  \begin{tabular*}{0.95\linewidth}{@{\extracolsep{\fill}}lrrr@{}}
    \toprule
    Configuration & Score $\uparrow$ & Latency (s) $\downarrow$ & Output tokens $\downarrow$ \\
    \midrule
    Claude Opus 4.6 & \textbf{135.26} (0.00\%) & 10.21 & 350 \\
    \midrule
    Qwen3.7-Max (thinking) & 134.15 ($-0.82\%$) & 24.87 & 1,750 \\
    Qwen3.7-Max (non-thinking) & 127.17 ($-5.99\%$) & 5.22 & 210 \\
    Qwen3.5-35B (thinking) & 128.34 ($-5.12\%$) & 66.42 & 3,920 \\
    Qwen3.5-35B (non-thinking) & 123.28 ($-8.86\%$) & 4.41 & 240 \\
    Qwen Turbo & 116.09 ($-14.17\%$) & \textbf{1.95} & \textbf{160} \\
    \bottomrule
  \end{tabular*}
\end{table}

As shown in Table~\ref{tab:model-efficiency}, Claude Opus~4.6 achieves the highest score 
(135.26), while Qwen Turbo has the lowest latency (1.95\,s) and output-token usage (160 tokens per call), with a 14.17\% score loss relative to Claude. 
Qwen3.7-Max in thinking mode comes within 0.82\% of Claude's score, but requires 2.44 times the latency and five times the output tokens. 
Its non-thinking configuration retains 94.01\% of Claude's score at approximately half the latency. 
For both Qwen models with paired thinking and non-thinking configurations, enabling thinking improves score but substantially increases latency and output-token usage.
Finally, longer outputs do not necessarily yield higher scores: Qwen3.5-35B in thinking mode has the highest latency and output-token usage 
but achieves a lower score than Claude and Qwen3.7-Max in thinking mode.

\subsection{Production A/B Test}

\begin{table}[htbp]
  \caption{DID-adjusted gains over the production baseline in the 14-day A/B test (pp: percentage points).}
  \label{tab:production-ab}
  \centering
  \small
  \setlength{\tabcolsep}{6pt}
  \begin{tabular*}{0.9\linewidth}{@{\extracolsep{\fill}}l*{4}{c}@{}}
    \toprule
    Method & GMV & Transactions & ROI & Target attainment\\
    \midrule
    \method{} & $\mathbf{+14.92\%}$ & $\mathbf{+7.17\%}$ & $\mathbf{+5.75\%}$ & \textbf{+1.12 pp}\\
    \bottomrule
  \end{tabular*}
\end{table}

We conduct a 14-day production A/B test on Taobao in a target Return on Ad Spend (tROAS) bidding scenario, randomly assigning campaigns
to treatment and control groups.
We use Qwen3.5-35B in non-thinking mode and compare against
the production SOTA, a fine-tuned DT-based bidding policy.
Bid multipliers are updated every 15 minutes (96 ticks per day),
with a 15-minute computation window per batch that accommodates
LLM inference.
The two groups record approximately 74,000 transactions and
millions of CNY in gross merchandise value (GMV).
Table~\ref{tab:production-ab} reports gains over the baseline,
adjusted by difference-in-differences (DID) using a seven-day
pre-experiment window to account for pre-existing traffic differences.
\method{} improves GMV by \textbf{14.92\%}, transaction counts by \textbf{7.17\%}, and ROI (the ratio of GMV to total ad spend) by \textbf{5.75\%}.
Target attainment measures the rate of achieving at least 80\% of the advertiser-set ROS target; \method{} improves this rate by \textbf{1.12 percentage points}.
These results demonstrate that, in production, \method{} increases GMV and transaction counts while improving spending efficiency and overall target attainment.

\section{Mechanism Analysis}
\label{sec:analysis}

In this section, we analyze the mechanism underlying \method{}.
We first quantify how TG, STM and MRR contribute to \method{}'s bidding
performance through prompt ablations.
We then examine how theory guidance shapes bidding decisions
through statistical analysis.

\subsection{Prompt Ablation and Shapley Attribution}
\label{sec:prompt-ablation}
We test all eight combinations of TG, STM and MRR using the same current state prompt.
Without STM, we retain the latest-tick outcome metrics but remove
the continually updated decision history and the \texttt{reflection}
field in the system prompt's output format.
The rest of the system prompt remains unchanged.

The Shapley value is an important concept from cooperative game theory that allocates a
group's joint payoff according to each member's marginal contributions~\cite{shapley1953value}.
We compute the Shapley value of each component as its average marginal
score gain over all \(3!=6\) component-addition orders, with the three
values summing to the gain from the base configuration to the full configuration. 
\begin{table}[htbp]
  \caption{Prompt ablation and Shapley attribution.}
  \label{tab:prompt-ablation}
  \centering
  \small
  \begin{subtable}{0.86\linewidth}
    \caption{Prompt ablation (score gains relative to P0 Base).}
    \label{tab:prompt-ablation-a}
    \centering
    \setlength{\tabcolsep}{3.5pt}
    \begin{tabular*}{\columnwidth}{@{\extracolsep{\fill}}lcccrr@{}}
      \toprule
      Condition & STM & TG & MRR & Score & Rel. gain \\
      \midrule
      P0 Base          & -- & -- & -- & 109.18 & 0.00\% \\
      \arrayrulecolor{black!25}\midrule\arrayrulecolor{black}  %
      P1 STM-only      & Y & -- & -- & 117.16 & \(+7.32\%\) \\
      P2 TG-only       & -- & Y & -- & 120.52 & \(+10.39\%\) \\
      P3 MRR-only      & -- & -- & Y & 120.33 & \(+10.22\%\) \\
      \arrayrulecolor{black!25}\midrule\arrayrulecolor{black}  %
      P4 STM+TG      & Y & Y & -- & 131.28 & \(+20.24\%\) \\
      P5 STM+MRR     & Y & -- & Y & 124.44 & \(+13.99\%\) \\
      P6 TG+MRR      & -- & Y & Y & 124.97 & \(+14.47\%\) \\
      \arrayrulecolor{black!25}\midrule\arrayrulecolor{black}  %
      \textbf{P7 Full} & Y & Y & Y & \textbf{135.26} & \textbf{\(+23.89\%\)} \\
      \bottomrule
    \end{tabular*}
  \end{subtable}

  \vspace{0.8em} %

  \begin{subtable}{0.86\linewidth}
    \caption{Shapley attribution (gain shares partition the 26.09-point gain over P0).}
    \label{tab:prompt-ablation-b}
    \centering
    \setlength{\tabcolsep}{4.5pt}
    \begin{tabular*}{\columnwidth}{@{\extracolsep{\fill}}lrr@{}}
      \toprule
      Module & Shapley value & Contribution \\
      \midrule  %
      Theory Guidance (TG)         & \textbf{10.51} & \textbf{40.30\%} \\
      Short-Term Memory (STM)      & 8.57           & 32.86\%          \\
      Multiplier Range Reference (MRR)  & 7.00           & 26.84\%          \\
      \bottomrule
    \end{tabular*}
  \end{subtable}
\end{table}

The full configuration achieves the highest mean score, improving over the base configuration 
by \textbf{23.89\%} (Table~\ref{tab:prompt-ablation}). 
Adding any component improves mean score across all combinations of the other two components.
TG contributes the largest share of the 26.09-point gain
(\textbf{40.30\%} under Shapley attribution), highlighting the
value of explicit bidding heuristics in guiding the LLM's adjustments.
STM accounts for 32.86\% of the gain, providing historical
context that helps the LLM reason about evolving bidding
conditions and adjust its decisions accordingly.
MRR accounts for the remaining 26.84\%, providing a coarse
reference that guides the LLM toward an appropriate multiplier
range and discourages excessively high or low multipliers.
We further find that TG yields larger gains when STM is available:
its marginal gain increases from 11.35 to 14.11 score points without MRR,
and from 4.64 to 10.82 points with MRR.
This complementarity suggests that theory guidance is more useful when
the LLM can interpret it alongside feedback on its own decisions.

\subsection{How Theory Guidance Shapes Decisions}
\label{sec:behavior}

We compare STM-only (P1) with STM+TG (P4), holding metric fields
and history length fixed, to examine how theory guidance shapes
decisions across advertisers and episodes.
We collect decision-level records from 12 advertisers over four
48-tick episodes each, yielding up to 2,304 observations per policy.
We first characterize the effects of TG on bidding selectivity by budget
pacing and CPA state, then examine how this selectivity relates
to the current multiplier and traffic opportunities.
To complement these results and build intuition on how theory guidance shapes the LLM's
reasoning within a single decision step, we also present a case study in Appendix~\ref{sec:case-study}.

\begin{figure}[htbp]
    \centering
    \includegraphics[width=0.71\linewidth]{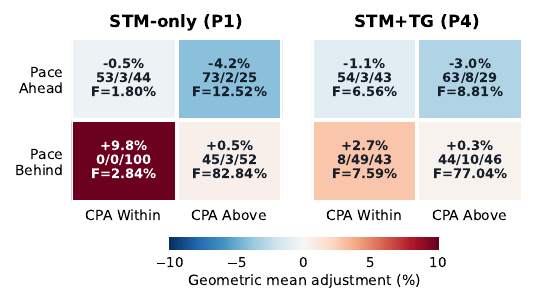}
    \caption{Actions by budget pacing and CPA state. Cells show geometric mean
    adjustment, decrease/hold/increase proportions, and state frequency (F) among valid decision ticks. 
    }
    \label{fig:behavior-quadrants}
\end{figure}

\paragraph{Theory guidance makes LLM bidding more selective.}
We group decisions into four combinations of budget pacing state (pace behind/ahead) and CPA ratio state (CPA within/above), splitting both ratios at \(1\). 
Spending pace is the budget-spent fraction divided by the elapsed-time fraction, with \(1\) denoting uniform spending over time. 
The CPA ratio is current CPA divided by its target.
Figure~\ref{fig:behavior-quadrants} shows that both policies follow the same average adjustment directions, but TG makes the LLM more selective about when and how much to adjust the multiplier. 
In the \textit{Pace Behind, CPA Within} state, STM-only increases the multiplier at every decision (mean \(+9.8\%\)), whereas STM+TG holds the multiplier unchanged in \(49.0\%\) of decisions and has a smaller mean increase of \(+2.7\%\).
This selectivity is accompanied by a lower frequency of \textit{CPA Above} states:
\(85.85\%\) for STM+TG versus \(95.36\%\) for STM-only.
The lower frequency is consistent with improved CPA control, particularly relevant to the score's quadratic penalty for CPA exceedance.

\begin{figure}[htbp]
    \centering
    \includegraphics[width=0.73\linewidth]{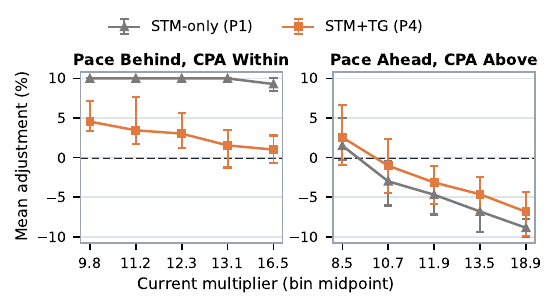}
    \caption{Geometric-mean adjustments by pre-decision multiplier, using
    shared bins within each state. Error bars are 95\%
    hierarchical-bootstrap confidence intervals.}
    \label{fig:behavior-alpha}
\end{figure}

\paragraph{Theory guidance makes LLM bidding more context-sensitive.}
We further examine how the magnitude of selective adjustments depends on the current bid multiplier.
Figure~\ref{fig:behavior-alpha} shows that, in the \textit{Pace Behind, CPA Within} state, STM-only stays near \(+10\%\) across pre-decision multiplier bins, whereas STM+TG's mean increase declines from approximately \(+4.5\%\) to \(+1.0\%\) as the multiplier rises. 
At an already high multiplier, further increases should depend on whether additional impressions remain cost-efficient. 
STM+TG's smaller increases are consistent with this heuristic.
In the \textit{Pace Ahead, CPA Above} state, both policies shift toward stronger reductions as the multiplier rises, with milder reductions under TG in the higher-multiplier bins.
Moderate adjustments leave room to assess their effects through subsequent feedback and refine later decisions.
Together, these patterns suggest that TG helps the LLM better account for the existing multiplier alongside budget pacing and CPA state when choosing adjustment magnitude.

\begin{figure}[htbp]
    \centering
    \includegraphics[width=0.84\linewidth]{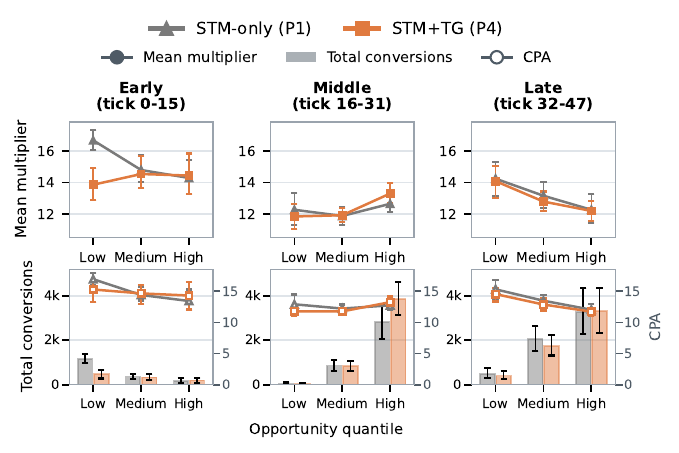}
    \caption{Bidding intensity, conversions (bars), and CPA (lines) by
    traffic opportunity (mean predicted conversion probability times impression count), using shared
    bins and matched advertiser--episode--tick observations. Error bars
    are 95\% hierarchical-bootstrap confidence intervals.}
    \label{fig:behavior-opportunity}
\end{figure}

\paragraph{Theory guidance helps the LLM capture better bidding opportunities.}
We finally examine how selective bidding translates into opportunity capture across episode stages.
Figure~\ref{fig:behavior-opportunity} compares bidding intensity and outcomes across traffic opportunities and episode stages. For early low-opportunity traffic, STM+TG uses lower multipliers than STM-only, acquiring fewer immediate conversions at lower CPA. 
For middle-stage high-opportunity traffic, it instead uses higher multipliers and obtains more conversions at slightly higher CPA; bidding intensity largely converges late in the episode. 
These contrasts are consistent with preserving budget early and committing more spending when valuable opportunities arise.
Overall, STM+TG achieves slightly more conversions with greater
spending efficiency. 
Together, these results show that TG supports more measured adjustments and better opportunity capture through joint consideration of constraint state, the current multiplier, episode timing, and recent efficiency feedback.

\section{Conclusion and Discussion}
\label{sec:discussion}

We present \method{}, a heuristic that turns theory-empowered decision contexts into bid adjustments 
directly through a general-purpose LLM, without an expert policy or bidding-specific policy training.
The context combines theory guidance, short-term memory, and a multiplier range reference 
to guide how the LLM weighs constraints, interprets feedback, and selects adjustments.
Evaluations on AuctionNet demonstrate that \method{} is competitive
with SOTA methods and adapts better to unseen constraints
than a Decision Transformer policy.
A 14-day production A/B test on Taobao further demonstrates its practical value by substantially increasing GMV and transaction counts while improving ROI and target attainment relative to the SOTA production baseline.
Our analysis identifies theory guidance as the largest contributor to performance gains among the three components.
It helps the LLM make more selective, context-sensitive adjustments and capture better bidding opportunities.
Together, these results suggest that numerical precision need not be the main obstacle to direct LLM bidding; well-designed guidance can enable effective decisions with the model's existing numerical capabilities.

More broadly, our findings suggest the potential of well-guided general-purpose LLMs for direct online decision-making tasks beyond auto-bidding.
Potential application domains include dynamic pricing, inventory
replenishment, and resource allocation, where decisions must balance
immediate returns against future demand and resource constraints.
The transferable idea is to express domain-specific theoretical insights
as decision contexts that guide how an LLM interprets the environment
and makes online decisions.
Decades of theoretical research on these problems have yielded
a wealth of insights, providing a promising foundation for extending
our LLM heuristic paradigm to practical applications.

\bibliographystyle{plainnat}
\bibliography{references}

@inproceedings{rtbagent2025,
  author = {Cai, Leng and He, Junxuan and Li, Yikai and Liang, Junjie and Lin, Yuanping and Quan, Ziming and Zeng, Yawen and Xu, Jin},
  title = {{RTBAgent}: A {LLM}-Based Agent System for Real-Time Bidding},
  booktitle = {Companion Proceedings of the ACM Web Conference 2025},
  year = {2025},
  pages = {2990--2999},
  doi = {10.1145/3701716.3715259}
}

@inproceedings{lbm2026,
  author = {Li, Yewen and Lyu, Zhiyi and Jiang, Peng and Cai, Qingpeng and Pan, Fei and An, Bo and Jiang, Peng},
  title = {{LBM}: Hierarchical Large Auto-Bidding Model via Reasoning and Acting},
  booktitle = {Proceedings of the ACM Web Conference 2026},
  year = {2026},
  doi = {10.1145/3774904.3792202}
}

@inproceedings{auctionnet2024,
  author = {Su, Kefan and Huo, Yusen and Zhang, Zhilin and Dou, Shuai and Yu, Chuan and Xu, Jian and Lu, Zongqing and Zheng, Bo},
  title = {{AuctionNet}: A Novel Benchmark for Decision-Making in Large-Scale Games},
  booktitle = {Advances in Neural Information Processing Systems},
  volume = {37},
  year = {2024},
  note = {Datasets and Benchmarks Track}
}

@inproceedings{yaoiterative,
  author = {Yao, Qingmao and Hu, Guangzheng and Huo, Yusen and Zhang, Zhilin and Yu, Chuan and Xu, Jian and Zheng, Bo and Deng, Xiaotie},
  title = {Iterative Scarcity-Guided Exploration: Bootstrapping Generative Auto-bidding from Narrow Support},
  booktitle={The Fortieth Annual Conference on Neural Information Processing Systems},
  year={2026},
  url = {https://openreview.net/forum?id=aTcHmMtkPR}
}

@article{sembid2026,
  author = {Zhu, Guanyu and Luan, Jining and Du, Hanwen and Fang, Xinyu and Xu, Sibo and Ni, Ersheng and Li, Hongji and Fang, Jincheng and Chen, Ronghao and Wang, Huacan and Lan, Xuanqi and Ni, Yongxin and Sun, Yiqi and Li, Youhua},
  title = {On the Role of Language Representations in Auto-Bidding: Findings and Implications},
  journal = {arXiv preprint arXiv:2605.05833},
  year = {2026}
}

@inproceedings{decisionllm2026,
  author = {Lv, Xiaowei and Zhang, Zhilin and Li, Yijun and Huo, Yusen and Ju, Siyuan and Li, Xuyan and Hong, Chunxiang and Wang, Tianyu and Wang, Yongcai and Sun, Peng and Yu, Chuan and Xu, Jian and Zheng, Bo},
  title = {{DecisionLLM}: Large Language Models for Long Sequence Decision Exploration},
  booktitle = {ICLR 2026 Workshop on AI for Mechanism Design and Strategic Decision Making},
  year = {2026}
}

@article{aigbr12026,
  author = {Dou, Yuejia and Wang, Hesong and Zhang, Xinyu and Wang, Tianyu and Zhang, Zhilin and Yu, Chuan and Xu, Jian and Zheng, Bo and Qi, Qi},
  title = {{AIGB-R1}: Self-Evolving Generative Auto-Bidding via Hierarchical Planner-Executor Optimization},
  journal = {arXiv preprint arXiv:2607.17281},
  year = {2026}
}

@article{sage2026,
  author = {Cai, Songyue and Wang, Lianyu and Gu, Shan and Xu, Ziru and Xu, Jian and Zhu, Xiaofeng and Zheng, Bo},
  title = {Strategy-Aware Parameter-Efficient Adaptation for {LLM}-based Auto-Bidding},
  journal = {arXiv preprint arXiv:2607.24232},
  year = {2026}
}

@article{langbp2026,
  author = {Ding, Jiaqi and Yang, Chuan and Meng, Linghui and Niu, Shengsheng and He, Jie and Lin, Zhangang and Law, Ching and Fang, Xiaolin},
  title = {{LangBP}: Language-Guided Reasoning and Acting for Joint Bidding and Pricing},
  journal = {arXiv preprint arXiv:2608.30343},
  year = {2026}
}

@inproceedings{zhang2014optimal,
  author = {Zhang, Weinan and Yuan, Shuai and Wang, Jun},
  title = {Optimal Real-Time Bidding for Display Advertising},
  booktitle = {Proceedings of the 20th ACM SIGKDD International Conference on Knowledge Discovery and Data Mining},
  year = {2014},
  pages = {1077--1086},
  doi = {10.1145/2623330.2623633}
}

@inproceedings{aggarwal2019constraints,
  author = {Aggarwal, Gagan and Badanidiyuru, Ashwinkumar and Mehta, Aranyak},
  title = {Autobidding with Constraints},
  booktitle = {Web and Internet Economics},
  year = {2019},
  pages = {17--30},
  doi = {10.1007/978-3-030-35389-6_2}
}

@article{balseiro2019pacing,
  author = {Balseiro, Santiago R. and Gur, Yonatan},
  title = {Learning in Repeated Auctions with Budgets: Regret Minimization and Equilibrium},
  journal = {Management Science},
  year = {2019},
  volume = {65},
  number = {9},
  pages = {3952--3968},
  doi = {10.1287/mnsc.2018.3174}
}

@inproceedings{chen2024throttling,
  author = {Chen, Zhaohua and Wang, Chang and Wang, Qian and Pan, Yuqi and Shi, Zhuming and Cai, Zheng and Ren, Yukun and Zhu, Zhihua and Deng, Xiaotie},
  title = {Dynamic Budget Throttling in Repeated Second-Price Auctions},
  booktitle = {Proceedings of the AAAI Conference on Artificial Intelligence},
  year = {2024},
  volume = {38},
  number = {9},
  pages = {9598--9606},
  doi = {10.1609/aaai.v38i9.28816}
}

@inproceedings{feng2023ros,
  author = {Feng, Zhe and Padmanabhan, Swati and Wang, Di},
  title = {Online Bidding Algorithms for Return-on-Spend Constrained Advertisers},
  booktitle = {Proceedings of the ACM Web Conference 2023},
  year = {2023},
  pages = {3550--3560},
  doi = {10.1145/3543507.3583491},
  url = {https://arxiv.org/abs/2208.13713}
}

@inproceedings{zhang2016feedback,
  author = {Zhang, Weinan and Rong, Yifei and Wang, Jun and Zhu, Tianchi and Wang, Xiaofan},
  title = {Feedback Control of Real-Time Display Advertising},
  booktitle = {Proceedings of the Ninth ACM International Conference on Web Search and Data Mining},
  year = {2016},
  pages = {407--416},
  doi = {10.1145/2835776.2835843}
}

@inproceedings{balseiro2024field,
  author = {Balseiro, Santiago R. and Bhawalkar, Kshipra and Feng, Zhe and Lu, Haihao and Mirrokni, Vahab and Sivan, Balasubramanian and Wang, Di},
  title = {A Field Guide for Pacing Budget and {ROS} Constraints},
  booktitle = {Proceedings of the 41st International Conference on Machine Learning},
  year = {2024},
  volume = {235},
  pages = {2607--2638},
  url = {https://proceedings.mlr.press/v235/balseiro24a.html}
}

@inproceedings{lucier2024autobidders,
  author = {Lucier, Brendan and Pattathil, Sarath and Slivkins, Aleksandrs and Zhang, Mengxiao},
  title = {Autobidders with Budget and {ROI} Constraints: Efficiency, Regret, and Pacing Dynamics},
  booktitle = {Proceedings of Thirty Seventh Conference on Learning Theory},
  year = {2024},
  volume = {247},
  pages = {3642--3643},
  url = {https://proceedings.mlr.press/v247/lucier24a.html}
}

@inproceedings{cai2017rlb,
  author = {Cai, Han and Ren, Kan and Zhang, Weinan and Malialis, Kleanthis and Wang, Jun and Yu, Yong and Guo, Defeng},
  title = {Real-Time Bidding by Reinforcement Learning in Display Advertising},
  booktitle = {Proceedings of the Tenth ACM International Conference on Web Search and Data Mining},
  year = {2017},
  pages = {661--670},
  doi = {10.1145/3018661.3018702}
}

@inproceedings{he2021uscb,
  author = {He, Yue and Chen, Xiujun and Wu, Di and Pan, Junwei and Tan, Qing and Yu, Chuan and Xu, Jian and Zhu, Xiaoqiang},
  title = {A Unified Solution to Constrained Bidding in Online Display Advertising},
  booktitle = {Proceedings of the 27th ACM SIGKDD Conference on Knowledge Discovery \& Data Mining},
  year = {2021},
  pages = {2993--3001},
  doi = {10.1145/3447548.3467199}
}

@inproceedings{korenkevych2024offline,
  author = {Korenkevych, Dmytro and Cheng, Frank and Balakir, Artsiom and Nikulkov, Alex and Gao, Lingnan and Cen, Zhihao and Xu, Zuobing and Zhu, Zheqing},
  title = {Offline Reinforcement Learning for Optimizing Production Bidding Policies},
  booktitle = {Proceedings of the 30th ACM SIGKDD Conference on Knowledge Discovery and Data Mining},
  year = {2024},
  pages = {5251--5259},
  doi = {10.1145/3637528.3671555}
}

@inproceedings{chen2021dt,
  author = {Chen, Lili and Lu, Kevin and Rajeswaran, Aravind and Lee, Kimin and Grover, Aditya and Laskin, Misha and Abbeel, Pieter and Srinivas, Aravind and Mordatch, Igor},
  title = {Decision Transformer: Reinforcement Learning via Sequence Modeling},
  booktitle = {Advances in Neural Information Processing Systems},
  year = {2021},
  volume = {34},
  pages = {15084--15097},
  url = {https://proceedings.neurips.cc/paper/2021/hash/7f489f642a0ddb10272b5c31057f0663-Abstract.html}
}

@inproceedings{guo2024diffbid,
  author = {Guo, Jiayan and Huo, Yusen and Zhang, Zhilin and Wang, Tianyu and Yu, Chuan and Xu, Jian and Zheng, Bo and Zhang, Yan},
  title = {Generative Auto-bidding via Conditional Diffusion Modeling},
  booktitle = {Proceedings of the 30th ACM SIGKDD Conference on Knowledge Discovery and Data Mining},
  year = {2024},
  pages = {5038--5049},
  doi = {10.1145/3637528.3671526}
}

@inproceedings{li2025gas,
  author = {Li, Yewen and Mao, Shuai and Gao, Jingtong and Jiang, Nan and Xu, Yunjian and Cai, Qingpeng and Pan, Fei and Jiang, Peng and An, Bo},
  title = {{GAS}: Generative Auto-bidding with Post-training Search},
  booktitle = {Companion Proceedings of the ACM Web Conference 2025},
  year = {2025},
  pages = {315--324},
  doi = {10.1145/3701716.3715226}
}

@inproceedings{gao2025gave,
  author = {Gao, Jingtong and Li, Yewen and Mao, Shuai and Jiang, Peng and Jiang, Nan and Wang, Yejing and Cai, Qingpeng and Pan, Fei and Jiang, Peng and Gai, Kun and An, Bo and Zhao, Xiangyu},
  title = {Generative Auto-Bidding with Value-Guided Explorations},
  booktitle = {Proceedings of the 48th International ACM SIGIR Conference on Research and Development in Information Retrieval},
  year = {2025},
  doi = {10.1145/3726302.3729987}
}

@inproceedings{mou2026pearl,
  author = {Mou, Zhiyu and Lv, Yiqin and Xu, Miao and Wang, Qi and Mao, Yixiu and Chen, Jinghao and Ye, Qichen and Li, Chao and Bai, Rongquan and Yu, Chuan and Xu, Jian and Zheng, Bo},
  title = {Enhancing Generative Auto-bidding with Offline Reward Evaluation and Policy Search},
  booktitle = {International Conference on Learning Representations},
  year = {2026},
  url = {https://proceedings.iclr.cc/paper_files/paper/2026/hash/1e0334fca3cd3c0a41bec242d1712ae8-Abstract-Conference.html}
}

@inproceedings{lei2026grad,
  author = {Lei, Yu and Zhao, Jiayang and Zhao, Yilei and Zhang, Zhaoqi and Cai, Linyou and Xie, Qianlong and Wang, Xingxing},
  title = {Generative Large-Scale Pre-trained Models for Automated Ad Bidding Optimization},
  booktitle = {Proceedings of the 32nd ACM SIGKDD Conference on Knowledge Discovery and Data Mining},
  year = {2026},
  pages = {2266--2277},
  doi = {10.1145/3770854.3783956}
}

@inproceedings{wu2026probid,
  author = {Wu, Binglin and Zhang, Yingyi and Li, Xianneng and Deng, Ruyue and Yue, Chuan and Zhang, Weiru and Zeng, Xiaoyi},
  title = {{PRO-Bid}: Pareto-Prioritized Regret Optimization for Constraint-Aware Generative Auto-Bidding},
  booktitle = {Proceedings of the 35th ACM International Conference on Information and Knowledge Management},
  year = {2026},
  doi = {10.1145/3799682.3841113}
}

@incollection{shapley1953value,
  author = {Shapley, Lloyd S.},
  title = {A Value for n-Person Games},
  booktitle = {Contributions to the Theory of Games, Volume II},
  editor = {Kuhn, Harold W. and Tucker, Albert W.},
  publisher = {Princeton University Press},
  year = {1953},
  pages = {307--317},
  doi = {10.1515/9781400881970-018}
}

@inproceedings{fujimoto2019bcq,
  author = {Fujimoto, Scott and Meger, David and Precup, Doina},
  title = {Off-Policy Deep Reinforcement Learning without Exploration},
  booktitle = {Proceedings of the 36th International Conference on Machine Learning},
  year = {2019},
  volume = {97},
  pages = {2052--2062},
  url = {https://proceedings.mlr.press/v97/fujimoto19a.html}
}

@inproceedings{kumar2020cql,
  author = {Kumar, Aviral and Zhou, Aurick and Tucker, George and Levine, Sergey},
  title = {Conservative {Q}-Learning for Offline Reinforcement Learning},
  booktitle = {Advances in Neural Information Processing Systems},
  year = {2020},
  volume = {33},
  pages = {1179--1191},
  url = {https://proceedings.neurips.cc/paper/2020/hash/0d2b2061826a5df3221116a5085a6052-Abstract.html}
}

@inproceedings{kostrikov2022iql,
  author = {Kostrikov, Ilya and Nair, Ashvin and Levine, Sergey},
  title = {Offline Reinforcement Learning with Implicit {Q}-Learning},
  booktitle = {International Conference on Learning Representations},
  year = {2022},
  url = {https://arxiv.org/abs/2110.06169}
}

@article{li2025cbd,
  author = {Li, Yewen and Gao, Jingtong and Jiang, Nan and Mao, Shuai and An, Ruyi and Pan, Fei and Zhao, Xiangyu and An, Bo and Cai, Qingpeng and Jiang, Peng},
  title = {Generative Auto-Bidding in Large-Scale Competitive Auctions via Diffusion Completer-Aligner},
  journal = {arXiv preprint arXiv:2509.03348},
  year = {2025},
  url = {https://arxiv.org/abs/2509.03348}
}

@article{osa2018imitation,
  author = {Osa, Takayuki and Pajarinen, Joni and Neumann, Gerhard and Bagnell, J. Andrew and Abbeel, Pieter and Peters, Jan},
  title = {An Algorithmic Perspective on Imitation Learning},
  journal = {Foundations and Trends in Robotics},
  year = {2018},
  volume = {7},
  number = {1--2},
  pages = {1--179},
  doi = {10.1561/2300000053}
}

@inproceedings{fujimoto2021td3bc,
  author = {Fujimoto, Scott and Gu, Shixiang Shane},
  title = {A Minimalist Approach to Offline Reinforcement Learning},
  booktitle = {Advances in Neural Information Processing Systems},
  year = {2021},
  volume = {34},
  pages = {20132--20145},
  url = {https://proceedings.neurips.cc/paper/2021/hash/a8166da05c5a094f7dc03724b41886e5-Abstract.html}
}

@inproceedings{yu2020mopo,
  author = {Yu, Tianhe and Thomas, Garrett and Yu, Lantao and Ermon, Stefano and Zou, James Y. and Levine, Sergey and Finn, Chelsea and Ma, Tengyu},
  title = {{MOPO}: Model-based Offline Policy Optimization},
  booktitle = {Advances in Neural Information Processing Systems},
  year = {2020},
  volume = {33},
  pages = {14129--14142},
  url = {https://proceedings.neurips.cc/paper/2020/hash/a322852ce0df73e204b7e67cbbef0d0a-Abstract.html}
}

@inproceedings{yu2021combo,
  author = {Yu, Tianhe and Kumar, Aviral and Rafailov, Rafael and Rajeswaran, Aravind and Levine, Sergey and Finn, Chelsea},
  title = {{COMBO}: Conservative Offline Model-Based Policy Optimization},
  booktitle = {Advances in Neural Information Processing Systems},
  year = {2021},
  volume = {34},
  pages = {28954--28967},
  url = {https://proceedings.neurips.cc/paper/2021/hash/f29a179746902e331572c483c45e5086-Abstract.html}
}

\clearpage
\appendix

\section{Additional Related Work}
\label{sec:related}

We supplement the introduction with a detailed discussion of related work on LLM-enhanced bidding.

\paragraph{LLM-enhanced bidding.}
LLMs enhance learned policies at different stages of the decision process.
At the representation level, SemBid supplies semantic embeddings from a
frozen LLM to a trained Decision Transformer~\cite{sembid2026}.
At the planning level, LBM and AIGB-R1 use language reasoning to guide
trained numerical executors~\cite{lbm2026,aigbr12026}; LangBP similarly
connects language instructions to joint bidding and pricing through target
states and learned execution~\cite{langbp2026}.
A third approach adapts the LLM backbone itself into a numerical policy:
DecisionLLM uses full fine-tuning~\cite{decisionllm2026}, whereas SAGE
trains lightweight adapters and an action head around a frozen
backbone~\cite{sage2026}.
Thus, in these methods, pretrained representations and reasoning enhance environment
interpretation or decision-making, but numerical action generation still
requires domain-specific training, either in a separate executor or in the
LLM policy itself. 
Their generalization performance therefore remains dependent on
the coverage and diversity of bidding experience available during training.

RTBAgent instead uses a general-purpose LLM to adjust a multiplier
provided by an expert policy such as LP~\cite{rtbagent2025}.
However, this expert-dependent approach retains the expert policy as the basis
for numerical decisions.
\section{Full Prompt}
\label{app:full-prompt}

We present the decision-context template used for the default
AuctionNet configuration, comprising TG, three-step STM, MRR,
and continuous change ratios in \([0.9,1.1]\).
For the production A/B test, we follow the same decision-context
framework, adapting the task specification and metric terminology
to the production setting.
Gray panels contain prompt text; colored component labels and notes outside
the panels are annotations for the reader.
Braces denote fields populated from the current state, recent decisions,
or advertiser configuration, replacing the illustrative numbers in the
example prompt. The budget-profile and CPA-profile guidance blocks are
included for the corresponding constraint regimes, using the median
thresholds described in Section~\ref{sec:decision-context}.
We retain the prompt's field names: \texttt{pValue} denotes predicted
conversion probability, the impression value \(\bidvalue\) in the main body.

\begingroup
\small
\raggedright
\setlength{\parindent}{0pt}
\setlength{\parskip}{3pt}
\definecolor{promptheading}{RGB}{31,90,106}
\newtcolorbox{bidprompt}[1]{
  breakable,
  colback=black!5,
  colframe=black!15,
  colbacktitle=black!5,
  coltitle=promptheading,
  fonttitle=\bfseries,
  title={#1},
  fontupper=\small,
  boxrule=0.3pt,
  arc=0pt,
  left=4pt,right=4pt,top=3pt,bottom=3pt,
  before skip=5pt,after skip=5pt
}

\begin{bidprompt}{System Prompt}

You are an expert real-time bidding strategy advisor for online ad auctions.

\textbf{Task Specification}

Maximize penalized reward over 48 ticks in the whole episode. Per-tick reward = total conversions in this tick.
Final score = total\_reward * penalty, where penalty = (cpa\_constraint / actual\_cpa)\textsuperscript{2} if CPA exceeds the constraint, else 1. CPA (Cost Per Action) = total\_cost / conversions.
This means moderate CPA overrun is survivable, but severe overrun destroys your score quadratically.

\textbf{Auction and Action Interface}

This is a second-price auction: you pay the second-highest bid, not your own.
bid = alpha * pValue. alpha is a scalar bid multiplier.
You directly control alpha by outputting a change\_ratio.

\textbf{Environment and Metric Definitions}

avg\_pValue is a conversion-rate scalar available before each tick's decision. Every 8 ticks form a fixed window.

conversion = total number of conversions from all winning traffic in this tick.
Expected conversion = total winning traffic * average pValue.

Spend pace = cumulative budget-spent fraction / elapsed-episode fraction. (1.0 = on track, $>$1.0 = ahead of schedule, $<$1.0 = behind)

won\_bid\_mean = average bid among exposed (charged) PVs.
won\_pvalue\_mean = average pValue (conversion rate proxy) among exposed PVs.
won\_cost\_mean = average actual cost per exposed PV.
pv\_exposed\_count = number of exposed PVs (actual charged impressions).

Note: tick\_cost = won\_cost\_mean * pv\_exposed\_count, and expected\_conversions = pv\_exposed\_count * won\_pvalue\_mean = tick\_cost * (won\_pvalue\_mean / won\_cost\_mean).

\textbf{Change Ratio Rules}

Range: change\_ratio must be within [0.9, 1.1]. 
This means you can adjust alpha by at most +/-10\% per tick.
change\_ratio = 1.0 means keep alpha unchanged.
change\_ratio = 0.9 means reduce alpha by 10\%.
change\_ratio = 1.1 means increase alpha by 10\%.
Example: If last\_alpha = 10.0 and change\_ratio = 1.1, then new\_alpha = 10.0 * 1.1 = 11.0.
Purpose: Use change\_ratio to smoothly adjust alpha based on current conditions. Avoid drastic swings.

\textbf{Output Format (CRITICAL: reflect FIRST, then output the override)}

You will receive the current state and your recent decision history with outcomes.
First reflect on past decisions, then output the change\_ratio for alpha adjustment. Output EXACTLY this JSON and nothing else:

\texttt{\{}

\texttt{"reflection": "<1-2 sentences: based on recent traffic history, evaluate your recent decisions. Must include: (1) pvnum and avg\_pValue trend; (2) won\_avg\_pvalue / won\_avg\_cost trend; (3) whether alpha adjustments achieved intended effect.>",}

\texttt{"reasoning": "<2-3 sentences: based on reflection and current state, weigh tradeoffs for the change\_ratio. Consider: traffic quality (pValue), cost efficiency (won\_avg\_pvalue / won\_avg\_cost), budget status, and CPA. Then predict the effects.>",}

\texttt{"change\_ratio": <float between 0.9 and 1.1>}

\texttt{\}}

\end{bidprompt}

\begin{bidprompt}{Current State}

Tick: \{tick\}/47 (tick\_remaining\_pct: \{remaining\_time\_pct\}\%)\par
Budget remaining: \{remaining\_budget\}/\{budget\} (\{remaining\_budget\_pct\}\%)\par
Spend pace: \{spend\_pace\}.\par
Traffic volume (pv num): \{pv\_num\}\par
Traffic volume remaining (estimated): \{remaining\_traffic\_pct\}\%\par
Traffic quality (avg pValue): \{avg\_pValue\}\par
Current CPA: \{cpa\} (constraint: \{cpa\_constraint\}, ratio: \{cpa\_ratio\})\par
Last change\_ratio: \{last\_change\_ratio\}\par
Last alpha (bid multiplier): \{last\_alpha\}\par
Last tick conversions: \{last\_conversions\}\par
Last spend pct: \{last\_spend\_pct\}\%\par
Last tick cost: \{last\_cost\}

\end{bidprompt}

\textit{STM note.} The following record template is repeated for the latest
three available decisions.
\begin{bidprompt}{Short-Term Memory (STM)}
\textbf{Recent Decisions \& Outcomes}
Step \{step\}: pv num=\{pv\_num\}, avg pValue=\{avg\_pValue\}, pace=\{spend\_pace\}
$\rightarrow$ Set alpha=\{alpha\}, change\_ratio=\{change\_ratio\}
$\rightarrow$ CPA \{cpa\_before\}$\rightarrow$\{cpa\_after\}, conversions=\{conversions\}, cost=\{spend\_pct\}\%\par
{\raggedright
[Exposed PV Stats] pv\_exposed\_count=\allowbreak\{exposed\_count\}, won\_bid\_mean=\allowbreak\{won\_bid\_mean\}, won\_pvalue\_mean=\allowbreak\{won\_pvalue\_mean\}, won\_cost\_mean=\allowbreak\{won\_cost\_mean\}, expected conversions=\allowbreak\{expected\_conversions\}\par}

\end{bidprompt}

\textit{TG note.} The budget-profile and CPA-profile guidance below are used only in AuctionNet.
In the production A/B test, we use only the general theory guidance within TG.

\begin{bidprompt}{Theory Guidance (TG)}

\textbf{[General Theory Guidance]}

\textbf{1. Budget Pacing}

You should dynamically plan budget consumption throughout the entire episode, using the remaining ticks and remaining PV volume as references for your spend pace. Maintain a steady spend pace to exhaust the full budget: spending too early misses tail traffic, while unspent budget yields zero reward.

Being behind early is normal; slight fluctuations around 1.0 are acceptable due to varying traffic value, competition intensity, and CPA status across ticks. If spend pace exceeds 1.2, be cautious: you are spending too fast and risk exhausting budget before tail traffic arrives.

\textbf{2. PValue Feature}

Spending budget on higher-pValue traffic yields higher expected conversions.

\textbf{3. Focusing on Cost-Efficiency}

When evaluating decisions, please pay special attention to:\par
(1) Cost-efficiency trend: Is (won\_pvalue\_mean / won\_cost\_mean) increasing or decreasing over recent ticks?\par
(2) Marginal value: Does increasing alpha still yield better-quality traffic, or is it hitting diminishing returns?

\textbf{[Budget-profile Guidance]}

For small budgets, apply the following additional guidelines alongside your general bidding strategy.

\textbf{(1) Prioritize cost efficiency (low won\_cost\_mean).}
Increasing alpha wins more PVs but raises won\_cost\_mean and lowers won\_pvalue\_mean (diminishing returns).

\textbf{(2) No Feedback Guard:}
When won\_cost\_mean is unavailable or zero across recent ticks AND alpha $\geq$ upper reference range, DO NOT increase alpha. Without cost data, you cannot distinguish `alpha too low' from `competitive market'. Blindly raising alpha risks winning at excessive cost once you finally break through.

\textbf{(3) Early Phase Tolerance:}
Being behind schedule early is NORMAL and EXPECTED.
Do NOT use low spend\_pace, CPA headroom, or low win rate as justification to increase alpha during this period.
Under-spending early is acceptable; overspending mid-auction is not recoverable.

\textbf{(4) Notice Pace Trend:}
In your reasoning, prioritize the spend\_pace TREND over its absolute value.
If spend\_pace is increasing rapidly across recent ticks, reduce alpha.
Rapid pace acceleration is a stronger signal than CPA headroom.

\textbf{[CPA-profile Guidance]}

For strict CPA constraint setting, apply the following additional guidelines alongside your general bidding strategy.
Under strict CPA constraints, exceeding the CPA limit is often unavoidable.
If the spend pace is significantly behind schedule, AND you are in a high-pValue window, consider: is there a sweet spot for alpha that (1) raises spend pace, and (2) controls CPA or (won\_pvalue\_mean / won\_cost\_mean)?

\end{bidprompt}

\textit{MRR note.} The lower and upper reference bounds are the 1st and
99th percentiles of bid multipliers in the training data provided by
AuctionNet~\cite{auctionnet2024}.
\begin{bidprompt}{Multiplier Range Reference (MRR)}

Based on historical data, alpha typically falls in the \{lower\_alpha\}--\{upper\_alpha\} range. Alpha too low may fail to win any auctions; alpha too high may cause excessive marginal cost. Use this range as a rough guide when estimating target alpha.
Consider the traffic conditions, reflect on whether your recent decisions achieved their intended effect, then decide.
\par
\end{bidprompt}
\endgroup

\section{AuctionNet Evaluation Settings}
\label{app:implementation}

We present the full details for AuctionNet evaluation settings.

\paragraph{Environment configuration.}
Both protocols use 48 advertisers and 48 decision ticks per episode.
AuctionNet-online follows the environment configuration of
ISGE~\cite{yaoiterative}, with 50,000 impressions per episode.
The dense and sparse settings have mean predicted conversion probabilities
of approximately \(0.05\) and \(0.005\), and CPA target ranges of
\([6,13]\) and \([60,130]\), respectively.
AuctionNet-offline evaluates policies on historical auction
logs~\cite{auctionnet2024}, with 500,000 impressions per episode.
The dense and sparse settings have mean predicted conversion
probabilities of approximately \(0.005\) and \(0.0005\), and CPA
target ranges of \([6,12]\) and \([60,130]\), respectively.
In both the dense and sparse settings, the two protocols share
approximately the same overall conversion opportunity, measured
as impression volume multiplied by the mean predicted conversion probability.

\paragraph{Competing policy sets.}
AuctionNet-online uses Abid~\cite{auctionnet2024},
PID~\cite{zhang2016feedback}, OnlineLP~\cite{auctionnet2024,aggarwal2019constraints},
BC~\cite{osa2018imitation}, BCQ~\cite{fujimoto2019bcq},
TD3+BC~\cite{fujimoto2021td3bc}, IQL~\cite{kostrikov2022iql},
MBRL-MOPO~\cite{yu2020mopo}, and MBRL-COMBO~\cite{yu2021combo}
to generate competitor bids during evaluation.
For AuctionNet-offline, historical competitor bids are generated by a
policy set containing CQL~\cite{kumar2020cql} in place of Abid, with the
remaining policy types unchanged.

\paragraph{DT training data.}
We train the online DT policy using the same full datasets and training
configuration as ISGE~\cite{yaoiterative}.
The dense and sparse datasets contain 5,376 and 5,040 complete
48-tick trajectories, respectively, with 16-dimensional states and a
one-dimensional bid-multiplier action.

\paragraph{Advertiser configurations and selection.}
In AuctionNet-online, advertisers are indexed from 0 to 47, with budgets in \([2000,4800]\).
The original benchmark configurations generally pair higher budgets with
tighter CPA targets and lower budgets with looser CPA targets;
very low-budget/tight-CPA and very high-budget/loose-CPA combinations
are absent.
For the 12-advertiser sample, we select low-budget advertisers
\(\{3,5,6,9\}\) with \(\budget\le2400\), medium-budget advertisers
\(\{0,2,7,10\}\) with \(2400<\budget<4100\), and high-budget advertisers
\(\{1,4,8,14\}\) with \(\budget\ge4100\).
Constraint adaptation uses advertisers 4 and 9, denoted by X and Y in
Table~\ref{tab:constraint-shift}, respectively.

\paragraph{Behavioral statistics.}
\label{app:behavior-statistics}
Figure~\ref{fig:behavior-alpha} uses five quantile bins of pre-decision
multiplier values, pooled across both policies within each constraint state.
Geometric-mean adjustments are
\(100[\exp(\operatorname{mean}(\log\changeratio))-1]\%\).
For Figure~\ref{fig:behavior-opportunity}, we retain observations
only when both policies have valid records for the same advertiser,
episode, and tick.
The low, medium, and high opportunity bins use shared tertile
boundaries computed across both policies and all episode stages.
Decision outcomes are aligned with the preceding adjustment;
aggregate CPA is total cost divided by total conversions.
For both figures, \(95\%\) confidence intervals are percentile intervals
from 2,000 bootstrap replicates per policy, resampling advertisers and
then their episodes while keeping each episode's eligible ticks together.

\section{Case Study}
\label{app:case-study}
\label{sec:case-study}

We present details for the case study on the usage of TG. 

\begin{figure}[htbp]
    \centering
    \includegraphics[width=0.74\linewidth]{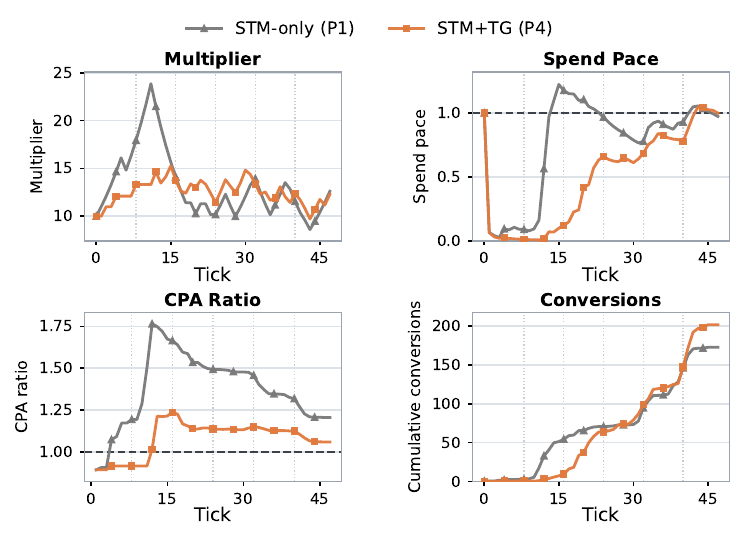}
    \caption{Bidding trajectories of STM-only and STM+TG. Conversions are aligned with the preceding action; the final action's outcome is
    unobserved. }
    \label{fig:behavior-trajectory}
\end{figure}

We compare STM-only (P1) and STM+TG (P4) over one episode for a low-budget advertiser with budget \(\budget=2400\) and CPA target \(\costtarget=11\), using identical initial conditions.
In Figure~\ref{fig:behavior-trajectory} and
Table~\ref{tab:case-study-decisions}, pace is the budget-spent
fraction divided by the elapsed-time fraction, and the CPA ratio
is cumulative CPA divided by its target.
Values above \(1\) indicate spending ahead of schedule and
exceeding the CPA target, respectively.

\begin{table}[htbp]
  \caption{Pre-decision conditions and relative multiplier adjustments at
  three decision points in Figure~\ref{fig:behavior-trajectory}.}
  \label{tab:case-study-decisions}
  \centering
  \small
  \setlength{\tabcolsep}{6pt}
  \begin{tabular*}{0.9\linewidth}{@{\extracolsep{\fill}}llrrrr@{}}
    \toprule
    Tick & Policy & Pace & CPA ratio & Multiplier & Adjustment\\
    \midrule
    \multirow{2}{*}{1} & STM-only (P1) & 0.07 & 0.89 & 10.0 & \textbf{+10\%}\\
    & STM+TG (P4) & 0.07 & 0.89 & 10.0 & \textbf{Hold}\\
    \midrule
    \multirow{2}{*}{19} & STM-only (P1) & 1.10 & 1.59 & 11.4 & \textbf{Hold}\\
    & STM+TG (P4) & 0.24 & 1.15 & 12.4 & \textbf{+8\%}\\
    \midrule
    \multirow{2}{*}{38} & STM-only (P1) & 0.87 & 1.34 & 12.3 & \textbf{+10\%}\\
    & STM+TG (P4) & 0.80 & 1.13 & 13.1 & \textbf{-8\%}\\
    \bottomrule
  \end{tabular*}
\end{table}

STM+TG initially accumulates fewer conversions but subsequently overtakes STM-only (Figure~\ref{fig:behavior-trajectory}), obtaining 201.6 versus 172.6 conversions, with a final recorded CPA ratio of 1.06 versus 1.20. 
We specifically study three representative ticks from the early, middle, and late stages.
Table~\ref{tab:case-study-decisions} summarizes the pre-decision conditions
and adjustments of both policies.
Their conditions are identical at tick 1; later conditions reflect their respective decision histories.
The quoted text below condenses the LLM's reflection and reasoning at each decision point.

\paragraph{Early stage: waiting for feedback (tick 1).}
At the shared initial state, STM-only treats the pacing deficit and CPA headroom as an immediate expansion signal: \textit{``I am spending far too slowly; CPA below the constraint gives me room to bid higher.''}
STM+TG instead holds: \textit{``It is only tick 1, and I lack reliable recent cost feedback, so I will hold steady and observe.''} 
TG's early-stage heuristic tempers the pacing signal until informative feedback becomes available.

\paragraph{Middle stage: recovering volume (tick 19).}
STM-only is ahead of schedule with a CPA ratio of \(1.59\). It holds the multiplier, distinguishing recent traffic from historical spending: \textit{``Recently won traffic is closer to the constraint, but historical spending keeps overall CPA high; I should stabilize rather than keep cutting.''} 
STM+TG is substantially behind schedule (pace \(0.24\)), with a CPA ratio of \(1.15\). It increases the multiplier by \(8\%\):
\textit{``Efficiency improved, but exposure and conversions fell; I will recover volume moderately while monitoring CPA.''} 
Its reasoning weighs the spending deficit against improved recent efficiency, supporting a moderate increase despite cumulative CPA pressure.

\paragraph{Late stage: limiting inefficient expansion (tick 38).}
Both policies now face underspending and CPA pressure, but choose opposite
directions. 
STM-only prioritizes recovering exposure:
\textit{``Reducing the multiplier too far yielded almost no exposure; I need more volume to accumulate conversions.''} 
STM+TG instead responds to the deteriorating efficiency of recent expansion:
\textit{``Further expansion is becoming less efficient. Despite being slightly behind schedule, I will reduce the multiplier to prioritize CPA control.''} 
Across the middle and late stages, STM+TG faces underspending and CPA pressure but selects opposite adjustments as recent cost efficiency first improves then deteriorates. Its reasoning combines constraint status with timing and action--outcome feedback.

\section{Short-Term Memory Window Length}
\label{app:stm-window}

We further study how the length of the STM window affects the performance of \method{}.

We vary the STM window from one to five steps in the full policy, keeping
the other components fixed. We use the shared AuctionNet-online-dense
setup with 12 advertisers and four episodes per advertiser, and report
mean scores based on expected conversions. One-step STM retains the previous decision's
pre-decision state, action, and outcome together with the reflection instruction;
it is distinct from removing STM in Table~\ref{tab:prompt-ablation}.

\begin{table}[htbp]
  \caption{Sensitivity to STM-window length. Score changes are relative to the
  three-step default.}
  \label{tab:stm-window}
  \centering
  \small
  \setlength{\tabcolsep}{6pt}
  \begin{tabular*}{0.78\linewidth}{@{\extracolsep{\fill}}lrrrrr@{}}
    \toprule
    STM steps & 1 & 2 & \textbf{3} & 4 & 5\\
    \midrule
    Score & 128.46 & 134.93 & \textbf{135.26} & 134.31 & 132.81\\
    Rel. diff. & \(-5.03\%\) & \(-0.25\%\) & -- & \(-0.71\%\) & \(-1.82\%\)\\
    \bottomrule
  \end{tabular*}
\end{table}

As shown in Table~\ref{tab:stm-window}, the three-step default achieves the highest mean score, but two and four steps remain within 1\%.
One step loses 5.03\%, while extending the window to five steps does not
improve performance. A short multi-step history is therefore sufficient
in this setting; adding more history does not yield monotonic gains.

\end{document}